\documentclass[10pt, a4paper]{article}
\usepackage[top=2.25cm, left=2.25cm, right=2.25cm, bottom = 2.25cm]{geometry}
\usepackage[UKenglish]{babel}
\usepackage{amsmath,amsfonts,amsthm,mathrsfs,enumitem,amssymb,graphicx,subcaption,psfrag,placeins,array,datetime}
\newdateformat{monthyeardate}{\monthname[\THEMONTH] \THEYEAR}
\usepackage{epsfig}

\usepackage{setspace}
\usepackage{mathtools}

\usepackage[dvipsnames]{xcolor}

\newcommand{\mR}{\mathbb R}

\newcommand{\sE}{{\mathcal E}}

\newcommand{\sG}{{\mathcal G}}

\newcommand{\sV}{{\mathcal V}}

\newcommand{\sH}{{\mathcal H}}

\newcommand{\spm}[1]{\left(\begin{smallmatrix}#1\end{smallmatrix}\right)}

\newcommand{\bpm}[1]{\begin{pmatrix}#1\end{pmatrix}}

\newcommand{\rd}{{\rm d}}

\newtheorem{theorem}{Theorem}[section]
\newtheorem{proposition}[theorem]{Proposition}
\newtheorem{corollary}[theorem]{Corollary}
\newtheorem{lemma}[theorem]{Lemma}

\theoremstyle{definition}

\theoremstyle{remark}
\newtheorem{remark}[theorem]{Remark}
\newtheorem{example}[theorem]{Example}

\numberwithin{equation}{section}
\numberwithin{figure}{section}

\usepackage{tikz}
\usepackage{tikz-3dplot}
\usetikzlibrary{automata,intersections,shapes,arrows,calc,positioning,decorations,shadows}
\usepackage{pgfplots}
\usepackage{pgfplotstable}
\pgfplotsset{compat=newest}
\usepackage{tkz-fct}
\usetikzlibrary{matrix,fit}
\usetikzlibrary{decorations.pathmorphing,patterns} 
\usepgfplotslibrary{fillbetween}
\usepackage{tikz-network,circuitikz}

\usepackage[urlcolor = black, colorlinks = true, citecolor=black, linkcolor = black]{hyperref}

\DeclareMathOperator{\image}{image}
\DeclareMathOperator{\rank}{rank}
\title{Hypergraphs for system dynamics, Part I: duality, state-space realisations, and transducers}
\author{Chris Guiver\thanks{School of Computing, Engineering, and the Built Environment, Edinburgh Napier University, Edinburgh, UK, \texttt{c.guiver@napier.ac.uk}}}

\date{\monthyeardate\today}
\begin{document}

\maketitle

\begin{abstract}
We develop a directed hypergraph framework for modelling interconnected physical systems across distinct energy domains. In contrast to classical linear graphs, the elements of a system are represented as vertices and its junctions as hyperedges, so that the hypergraph is read directly from a system diagram. Through and across variables are functions on the vertices, and the conservation laws are expressed by the incidence matrix and a vertex cycle matrix, whose associated spaces are orthogonal complements. We show that this hypergraph is the vertex-edge dual of the classical linear graph, with the same through and across variables, and that no planarity is required. We then give necessary and sufficient rank conditions, which exclude certain loops and cut-sets, under which the conservation laws and constitutive relations determine an explicit state-space model. For linear dissipators and possibly nonlinear energy storage, this model is port-Hamiltonian with feedthrough. Finally, we incorporate ideal transducers by allowing weighted incidence matrices, and extend the realisation results to multi-domain systems containing transducers. The framework captures the complete interconnection structure of a system, including its transducers, and so provides a starting point for studying how network topology shapes dynamics, and for hypergraph-based methods in the analysis and control of multi-domain physical systems.
\end{abstract}

{\bfseries Keywords:} directed hypergraphs, incidence matrix, linear graphs, multi-domain physical systems,
port-Hamiltonian systems, state-space realisation, system dynamics, Tellegen's theorem,
transformers and gyrators, vertex-edge duality

{\bfseries MSC(2020):}
05C50, \; 
05C65, \; 
34A09, \; 
93C05, \; 
94C15, \; 

%
%

\section{Introduction}\label{sec:intro}

%
%
Most modern engineered systems comprise interconnected subsystems spanning several energy domains. In wave-energy conversion, for example, ocean waves (a fluid subsystem) drive a floating body (a mechanical subsystem) connected through a power take-off to a generator (an electrical subsystem), whose output must in turn be conditioned before it can be connected to a utility grid~\cite{said2021grid}. The classical discipline of {\em system dynamics}~\cite{rowell1997system,desilva2022modeling} describes such systems in a domain-agnostic way. Each subsystem is modelled by pairs of power-conjugate {\em through} and {\em across} variables, by conservation laws at junctions and around loops, and by one-port {\em elements} which store, dissipate or supply energy, such as inductors, capacitors, resistors, and sources in the electrical domain. Subsystems in different domains are coupled by {\em transducers}, two-port elements which convert energy between them, such as electrical transformers, gear trains, and electric motors. This description is the basis for the analysis, simulation and control of multiphysical systems.

%
%
Several graphical frameworks formalise this description. In the {\em linear-graph} approach~\cite{rowell1997system,desilva2022modeling,trent1955isomorphisms,koenig1967analysis}, one-port elements are the edges of a directed graph and junctions are its vertices, so that the conservation laws are expressed through its incidence and cycle matrices. Transducers, however, have no graph-theoretic representation there. Instead, a transducer is drawn as two edges, one for each port, and its defining equations are imposed in addition to the graph. {\em Bond graphs}~\cite{paynter1961analysis,montbrun1991survey,borutzky2009bond,borutzky2010bond} treat transformers and gyrators as two-port nodes on an equal footing with the other elements. The price is a layer of auxiliary {\em $0$-junctions} and {\em $1$-junctions}, of common effort and common flow, respectively, so that a bond graph is not read off a schematic directly but obtained by decomposing it into parallel and series connections. {\em Port-Hamiltonian systems theory}~\cite{van2006port,jacob2012linear,van2014port} provides an energy-based mathematical structure, namely a Dirac structure describing power-conserving interconnection together with energy storage and dissipation, and a rich control theory built on passivity and dissipativity~\cite{brogliato2020dissipative,ortega2001putting}. For port-Hamiltonian systems on graphs~\cite{vanderschaft2013port}, the Dirac structure is generated by the incidence matrix of a graph whose edges carry the elements, which is closely related both to the linear-graph approach and to the present work. The behavioural approach of Willems~\cite{willems2007behavioral,willems2010terminals} models a circuit by the behaviour of its terminal currents and potentials, and distinguishes sharply between {\em terminals}, which are for interconnection, and {\em ports}, which are sets of terminals whose currents sum to zero, and along which alone energy transfer is meaningful~\cite{willems2010terminals}. For hierarchical modelling, \cite{willems2010terminals} reverses the classical convention, placing subcircuits in the vertices of a digraph and terminal connections in its edges, with external terminals as {\em leaves}, that is, edges incident to a single vertex. A junction of three or more terminals is then represented by an additional {\em connector} element.

%
%
Hypergraphs, whose edges may join any number of vertices, have long been used to represent electrical circuits in electronic design automation. Dating back to the 1970s, the authors of~\cite{schweikert1972proper} already observed that a graph is an inadequate model for circuit partitioning, since a net joining several components is not represented faithfully by edges between pairs of them, and proposed modelling components as vertices and nets as hyperedges. This convention underlies hypergraph partitioning for very large scale integration (VLSI) design~\cite{karypis1999multilevel}, circuit planarization~\cite{feinberg1997hypergraph}, partitioning for hardware emulation~\cite{xu2025efficient}, and, more recently, learning on directed hypergraph representations of netlists~\cite{luo2024hnn}. It also appears in patents, for example for partitioning a netlist across the tiers of a three-dimensional integrated circuit~\cite{sarhan2016circuit_ieee}. The patent~\cite{charruau2002simulation_ieee} concerns time-domain simulation of signal propagation in electrical networks where the network is modelled by a directed graph, which is used to order the state variables so that the matrices of the simulation are banded, and hypergraphs enter only through a remark on the duality between vertices and edges. Beyond circuits, hypergraphs derived from bond graphs have been proposed for the organisational and functional modelling of systems of systems~\cite{abdesselam2016bond}. (The {\em hypergraph categories} used in compositional treatments of passive networks~\cite{baez2018compositional} are a different, category-theoretic notion.) In all of these works the hypergraph encodes connectivity for combinatorial or computational purposes, such as partitioning, layout, ordering or learning. 
The closest antecedent of the viewpoint taken here is the hierarchical modelling of~\cite{willems2010terminals}, in which elements are vertices but connections remain pairwise edges, so that junctions appear as connector vertices. Replacing each connector, together with its incident edges, by a single hyperedge, and each remaining edge by a hyperedge with two vertices, yields the elements=vertices hypergraph considered presently, up to orientation conventions. Nevertheless, to the best of our knowledge, through and across variables, the duality with linear graphs, the derivation of state-space models, and transducers have not previously been developed on the hypergraph in which elements are vertices and junctions are hyperedges.

%
%
In this work we propose directed hypergraphs as a modelling framework for system dynamics, in which the elements of a physical system are the vertices and its junctions are the hyperedges. We call this the {\em elements=vertices hypergraph}. It is read directly from a schematic, in any energy domain, and through and across variables are functions on its vertices. Our contributions are summarised as follows.
\begin{enumerate}[label = (\roman*)]
    \item {\em Modelling.} The conservation laws become~$M^\top t = 0$ and~$C^\top a = 0$, for the incidence matrix~$M$ and a vertex cycle matrix~$C$, and the spaces of through and across vertex functions are orthogonal complements. From this a sharpened form of Tellegen's theorem~\cite{tellegen1952general} is obtained (Lemma~\ref{lem:fundamental_subspaces}). Electrical and mechanical examples are given in Section~\ref{sec:modelling_hypergraph}.
    \item {\em Duality.} The elements=edges linear graph of system dynamics is the vertex-edge dual of the elements=vertices hypergraph, in the sense of Berge, and the two carry the same through and across functions (Proposition~\ref{prop:duality}). Planarity is not required.
    \item {\em State-space realisations.} For linear dissipators and possibly nonlinear energy storage, the conservation laws and constitutive relations determine an explicit state-space system if, and only if, two rank conditions on~$M$ and~$C$ hold, which exclude loops of elements with known across variables and cut-sets of elements with known through variables. The resulting system is port-Hamiltonian with feedthrough (Theorem~\ref{thm:linear_realisation}). The result is coordinate-free, and relies only on the sharpened Tellegen theorem mentioned above. Briefly, when either condition fails, a differential-algebraic description is obtained instead.
    \item {\em Transducers.} Allowing real weights in the incidence matrix, an ideal transformer becomes a single vertex of the elements=vertices hypergraph, defined by one weighted row of~$M$, and a single weighted hyperedge of its vertex-edge dual (Lemma~\ref{lem:transformer_vertex'}). The realisation theorem then applies without change (Corollary~\ref{cor:transformer_realisation'}). A gyrator becomes a transformer after the through and across variables of one subsystem are interchanged, again without planarity (Lemma~\ref{lem:swap'} and Proposition~\ref{prop:gyrator'}). The upshot is that transducers are precisely the place where hyperedges become unavoidable in the elements=edges picture.
\end{enumerate}
The mathematics underpinning our development is elementary linear algebra, with the incidence matrix and a vertex cycle matrix as the essential ingredients. Signed, weighted representations of ideal transformers are natural, and algebraic and topological treatments of networks containing ideal transformers are classical~\cite{belevitch1968classical,narayanan1987topological,narayanan1997submodular}. Closest to the present work is the {\em implicit linear algebra} of Narayanan~\cite{narayanan2016implicit,narayanan2020implicit,narayanan2021implicit}, in which a network is described by its spaces of admissible voltage and current vectors, which are orthogonal complements, together with a device characteristic. A multiport ideal transformer is there any device whose voltages and currents range over a subspace and its orthogonal complement, and unique solvability of static linear networks, including those with ideal transformers and gyrators, is characterised in terms of these spaces. For networks with transformers and gyrators, however, well-posedness is tested by computation with a circuit simulator, and purely structural tests are left open~\cite{narayanan2021implicit}. Implicit linear algebra also deliberately avoids state equations~\cite{narayanan2016implicit}, whereas the present paper derives them. The contribution here is to place transducers within the hypergraph and duality framework, where a transformer is a single weighted row of the incidence matrix, and where transducers inherit the realisation theorem, with its rank conditions, and the duality with linear graphs.

%
%
A further motivation for the present work is optimal control. The {\em energy-balance method}~\cite{guiver2024energy} addresses problems of maximising the extracted energy from physical systems modelled by linear graphs. It rests on the energy-balance identity
\begin{equation}\label{eq:energy_balance}
E(t_1) - E(t_0) + \int_{t_0}^{t_1} P_{\rm c}\, \rd t = \int_{t_0}^{t_1} P_{\rm e}\, \rd t - \int_{t_0}^{t_1} P_{\rm d}\, \rd t\,,
\end{equation}
a consequence of Tellegen's theorem, in which~$E$ is the energy stored in the system, $P_{\rm c}$ is the power extracted through the control port, $P_{\rm e}$ is the power supplied by an external source, and~$P_{\rm d} \geq 0$ is the power dissipated. The left-hand side of~\eqref{eq:energy_balance}, the change in stored energy plus the extracted energy over the window~$[t_0, t_1]$, is to be maximised by choice of the control. This is equivalent to maximising the right-hand side, which does not involve the control directly and is often a much simpler problem. (A static counterpart is the classical maximum power transfer problem, treated for general linear multiports in~\cite{narayanan2020implicit}.) In~\cite{guiver2024energy} the method is combined with a splitting of the linear graph, which further simplifies the problem. The underlying idea has also been applied to optimal control problems in natural resource management~\cite{guiver2025determination}, where it characterises the singular arcs of the associated input-constrained problems, and to heaving wave-energy converters~\cite{guiver2024method}. One limitation of the energy-balance method of~\cite{guiver2024energy} is that it applies to physical systems modelled as linear graphs which, as already mentioned, do not readily admit a graph-theoretic treatment of transducers. The hypergraph framework proposed here removes this modelling barrier, and extending the method itself is the subject of future work.

Connecting to other literature, optimal control problems whose cost is the energy supplied through the ports of a port-Hamiltonian system have recently been studied in depth. For linear port-Hamiltonian systems with input constraints, state transition with minimal energy supply leads to singular optimal control problems whose solutions exhibit a turnpike towards the subspace on which no energy is dissipated~\cite{schaller2021control}. These results have been extended to port-Hamiltonian descriptor systems and to ordinary differential equations with feedthrough~\cite{faulwasser2022optimal}, to infinite-dimensional systems~\cite{philipp2021minimizing}, and to irreversible thermodynamic systems with costs combining energy supply, entropy production and exergy~\cite{maschke2022optimal,philipp2024optimal}, and the regularity of the resulting singular arcs has been analysed in~\cite{faulwasser2025hidden,aronna2024second}. These works start from a given port-Hamiltonian model. The energy-balance method shares their physically-motivated cost, but differs in approach: it uses the balance identity~\eqref{eq:energy_balance} to eliminate the control, which can obviate the Pontryagin principle altogether, and it uses the topology of the network, through the splitting, to reduce the problem. The present paper provides the modelling layer common to both. Theorem~\ref{thm:linear_realisation} produces, from the hypergraph, port-Hamiltonian systems with feedthrough of the type considered in~\cite{faulwasser2022optimal}, and identifies topologically when a descriptor formulation is needed instead. Developing an energy-balance method on hypergraphs, in which the splitting becomes a hypergraph cut, is left for future work (Section~\ref{sec:summary_splitting}).

%
%
The remainder of the paper is organised as follows. Section~\ref{sec:preliminaries} collects preliminaries on directed hypergraphs, and Section~\ref{sec:modelling_hypergraph} describes physical systems as elements=vertices hypergraphs. Sections~\ref{sec:duality}, \ref{sec:state_space} and~\ref{sec:transducers} contain the main results on duality, state-space realisations, and transducers, respectively. Section~\ref{sec:summary} contains a summary, a comparison with bond graphs, and directions for future research.

\section{Hypergraph preliminaries}\label{sec:preliminaries}

We collect the requisite graph- and hypergraph-theoretic notation and terminology. For further background the reader is referred to, for example,~\cite{MR1013569,MR4633503}, and to~\cite{gallo1993directed} for directed hypergraphs. We consider a finite directed hypergraph without self-loops, and with possibly multiple hyperedges sharing the same tail and head sets. This can be formally described by a triple~$\sH = (\sV,\sE,\iota)$ where~$\sV$ is the finite set of vertices (also called nodes),~$\sE$ is the finite set of hyperedges, and 
\[
 \iota:\sE\to\big\{(T,H)\in \mathcal{P}(\sV)\times \mathcal{P}(\sV) : T \cap H = \emptyset \text{ and } T,H \neq \emptyset \big\}
\]
is the {\em incidence function}. Here the terms $T$ and $H$ denote tails and heads of hyperedges, respectively. For clarity in what follows, we view directed graphs as special cases of directed hypergraphs (where $|T|=|H|=1$), and note that the inclusion of multiple edges leads to what some authors term {\em multigraphs}.

For each vertex~$i \in \sV$, its {\em in-degree} is the number of hyperedges~$j \in \sE$ such that~$i \in H_j$, and its {\em out-degree} is the number of hyperedges~$j \in \sE$ such that~$i \in T_j$.

We relate matrices and vectors to our (hyper)graphs. The hyperedges and vertex sets are ordered by writing~$\sE=\{1,\ldots,m\}$ and~$\sV=\{1,\ldots,n\}$, and for each hyperedge~$j \in \sE$ we write~$\iota(j) = (T_j, H_j)$. A function~$f:\sE\to\mR$ defined on the edges of a hypergraph is identified with a vector in~$\mR^m$, and similarly a function~$\phi:\sV\to\mR$ defined on the vertices of a hypergraph is identified with a vector in~$\mR^n$. 

%
%
Let~$M$ denote the (signed)~$n \times m$ incidence matrix for~$\sH$, that is,
\begin{align*}
M_{ij}&=1 & & \hspace{-3cm}\text{if $i \in T_j$ (hyperedge~$j$ starts at vertex~$i$),} \\
M_{ij}&=-1 & &\hspace{-3cm}\text{if $i \in H_j$ (hyperedge~$j$ ends at vertex~$i$), and} \\
M_{ij}&=0 & &\hspace{-3cm}\text{otherwise (hyperedge~$j$ is not incident to vertex~$i$).}
\end{align*}
A vertex function $t\in\mR^n$ is called {\em through} if
\begin{equation}\label{eq:through_function_vertex}
 M^\top t = 0\,.
\end{equation}
Similarly, an edge function $t\in\mR^m$ is called {\em through} if
\begin{equation}\label{eq:through_function_edge}
  M t = 0\,.
\end{equation}
We next introduce two matrices that describe the corresponding cycle spaces. There are several notions of cyclicity for hypergraphs, but the concepts we require are as follows. A {\em vertex cycle matrix}~$C$ is any matrix whose columns form a basis of~$\ker M^\top$, and an {\em edge cycle matrix}~$B$ is any matrix whose columns form a basis of~$\ker M$. Throughout, we write~$\ell := \rank M$. By the rank--nullity theorem, $\dim\ker M^\top = n - \ell$
and~$\dim \ker M = m - \ell$, so that~$C \in \mR^{n \times (n-\ell)}$ and~$B \in \mR^{m\times(m-\ell)}$. Neither matrix is unique, but any two choices differ by right multiplication by an invertible matrix, so none of the conditions below depends on the choice.

A vertex function~$a \in \mR^n$ is called {\em across} if~$a \in \image M$. Similarly, an edge function~$a \in \mR^m$ is called {\em across} if~$a \in \image M^\top$. We write
\[
\mathcal{T} := \ker M^\top \quad \text{and} \quad \mathcal{A} := \image M\,,
\]
for the spaces of through and across vertex functions, respectively. These definitions are characterised below.

%
%
\begin{lemma}\label{lem:fundamental_subspaces}
For any directed hypergraph with incidence matrix~$M$, the decompositions
\[
\mR^n = \ker M^\top \oplus \image M = \mathcal{T} \oplus \mathcal{A} \qquad\text{and}\qquad \mR^m = \ker M \oplus \image M^\top
\]
are orthogonal. In particular, $\mathcal{A} = \mathcal{T}^\perp$, $\mathcal{A} = \ker C^\top$, and
\begin{equation}\label{eq:dimension_count}
\dim \mathcal{T} + \dim \mathcal{A} = n\,.
\end{equation}
Consequently:
\begin{enumerate}[label = {\rm (\roman*)}]
  \item a vertex function~$a$ is across if, and only if, 
 \begin{equation}\label{eq:hypergraph_across_vertex}
 C^\top a = 0\,;
\end{equation}
  \item an edge function~$a$ is across if, and only if,
  \begin{equation}\label{eq:hypergraph_across_edge}
 B^\top a = 0\,;
\end{equation}
  \item {\em (Tellegen~\cite{tellegen1952general})} if~$t$ and~$a$ are through and across vertex functions, respectively,
        then~$a^\top t = 0$, and likewise for edge functions.
\end{enumerate}
\end{lemma}

\begin{proof}
For any real matrix, $\image M = (\ker M^\top)^\perp$. Claims (i) and (ii) are immediate from this, for example, 
$a \in \image M$ if, and only if, $a$ is orthogonal to the columns of~$C$, which span~$\ker M^\top$. For Tellegen, let~$t$ and~$a$ be through and across vertex functions, respectively. In particular, $a = Mv$ for some $v$. Then we simply use~\eqref{eq:through_function_vertex} to compute
\[ t^\top a = t^\top M v = 0\,. \qedhere \]
\end{proof}
The equality~$\mathcal{A} = \mathcal{T}^\perp$ strengthens Tellegen's theorem~(iii) from an inclusion to an equality, and the resulting dimension count~\eqref{eq:dimension_count} will make the realisation problem of Section~\ref{sec:state_space} square. For graphs, with elements as edges, this equality between the spaces of admissible currents and voltages is itself often called Tellegen's theorem, and it is the starting point of implicit linear algebra~\cite{narayanan2020implicit}.

%
%
A directed hypergraph is said to be {\em connected} if any two vertices are joined by an alternating sequence of incident vertices and hyperedges (ignoring orientation), and we call it {\em $2$-regular} if every vertex belongs to the tail of exactly one hyperedge and the head of exactly one hyperedge. (This is stronger than the undirected notion, in which every vertex merely has degree two.)

\begin{lemma}\label{lem:kernel_dimension_one}
If~$\sH$ is connected and $2$-regular, then~$\ker M = \operatorname{span}\{\mathbf 1\}$, and so $\rank M = \ell = m-1$. Moreover, $C \in \mR^{n\times(n-m+1)}$, and~$B = \mathbf{1}$ (up to scaling).
\end{lemma}

\begin{proof}
Since every vertex of $\sH$ has in-degree $1$ and out-degree $1$, and $T_j \cap H_j = \emptyset$ for every~$j$, each row of $M$ contains precisely one $1$ and one $-1$. Hence $M\mathbf{1} = 0$, so $\operatorname{span}\{\mathbf{1}\} \subseteq \ker M$.

Conversely, let $x \in \ker M$. For any vertex $i$, the $i$th row of $M x = 0$ yields $x_j - x_k = 0$, where $j$ and $k$ are the two hyperedges incident to $i$. Because $\sH$ is connected, any two hyperedges are joined by an alternating sequence of incident vertices and hyperedges; propagating equality along this sequence shows that all entries of $x$ are equal. Thus $x \in \operatorname{span}\{\mathbf{1}\}$, giving $\ker M = \operatorname{span}\{\mathbf{1}\}$ and $\dim\ker M = 1$.
\end{proof}

\begin{remark}\label{rem:edge_functions_trivial}
Under the hypotheses of Lemma~\ref{lem:kernel_dimension_one}, the edge across condition~\eqref{eq:hypergraph_across_edge} reduces to the single equation~$\mathbf{1}^\top a = 0$, and the through edge functions are the constant ones. As such, edge functions on such a hypergraph carry little information. They become the interesting objects only after passing to the vertex--edge dual in Section~\ref{sec:vertex_edge_duality}, where the edges of the dual are the vertices of~$\sH$.
\end{remark}

%
%

\section{Physical systems as hypergraphs}\label{sec:modelling_hypergraph}

We introduce the elements=vertices hypergraph as a modelling tool for system dynamics in the electrical energy domain, starting from a circuit diagram. However, the framework is general and other energy domains are treated at the end of the section. For the moment we assume that the electrical circuit:

\begin{enumerate}[label = (A\arabic*)]
        \item \label{A:connected} is connected (any two elements are joined by a path of wires and elements); and
	\item \label{A:one-port} contains no transformers or gyrators (two-port elements). 
    \end{enumerate}
Initially, we are only interested in conservation laws (Kirchhoff's laws). This means that which specific (one-port) elements appear in the circuit diagram is irrelevant. Therefore, each one-port element is replaced with a circle. The diagram that is obtained is, in fact, the drawing of a directed hypergraph, denoted~$\sH$: the circles are vertices of the hypergraph and the wires are hyperedges. Here a {\em wire} means a maximal set of electrically connected conductors (a node, or net, of the circuit). They are hyperedges rather than edges since they typically connect more than two vertices. We obtain a \emph{directed} hypergraph since the arrows in the circuit diagram indicating the direction of current give us directed hyperedges. 
Voltage across elements and current through elements in the circuit diagram can be seen as functions on the vertices of the hypergraph. This construction is called an {\em elements=vertices hypergraph}.

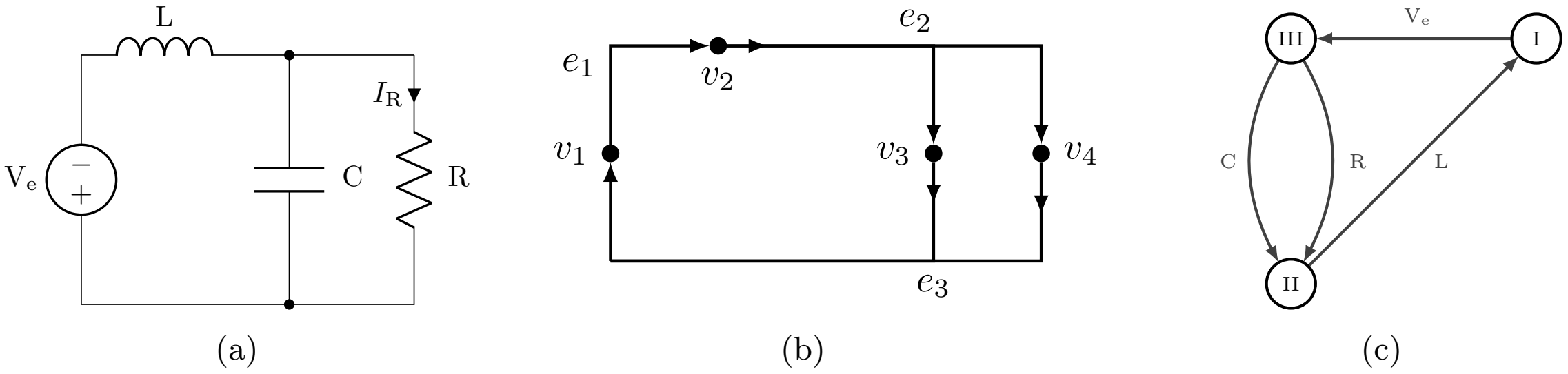
\begin{figure}[h!]%
\centering
\begin{subfigure}{0.32\textwidth}
\centering
\resizebox{!}{3cm}{\begin{circuitikz}[american]
 \draw (0,0) to[vsource, l=$\mathrm{V}_\mathrm{e}$] (0,3);
 \draw (0,3) to[L=$\mathrm{L}$] (2,3) to[short] (4,3);
\draw (2.5,3) to[C =~$\mathrm{C}$,*-*] (2.5,0);
\draw (4,3) to[R =~$\mathrm{R}$,i>_=$I_{\mathrm{R}}$] (4,0) to[short] (0,0);
\end{circuitikz}}
\caption{}%
\label{fig:circuit}%
\end{subfigure}\hspace{1ex}%
\begin{subfigure}{0.32\textwidth}
\centering
\resizebox{!}{3cm}{
\begin{tikzpicture}[decoration={
    markings,
    mark=at position 0.1 with {\arrow{latex}}}
    ] 
	\node[circle, fill = black, draw, inner sep=1.5pt,minimum size=1.5pt, label=left:{$v_1$}] (Cs) at (0,0){};
	\node[circle, fill = black, draw, inner sep=1.5pt,minimum size=1.5pt, label=below:{$v_2$}] (L) at (1,1){}; 
	\node[circle, fill = black, draw, inner sep=1.5pt,minimum size=1.5pt, label=left:{$v_3$}] (C) at (3,0){}; 
	\node[circle, fill = black, draw, inner sep=1.5pt,minimum size=1.5pt, label=right:{$v_4$}] (R) at (4,0){}; 
\draw[thick,-latex] ($(Cs)-(0,1)$) -- (Cs);
\draw[thick,postaction={decorate}] (C) |-($(Cs)-(0,1)$) node[pos = 0.5, below]{$e_3$} ;
\draw[thick,-latex] (Cs) |- (L)node[pos = 0.4, left]{$e_1$} ;
\draw[thick,-latex] (L) -| (C);
\draw[thick,postaction={decorate},-latex] (L) -| (R)node[pos = 0.3, above]{$e_2$} ;
\draw[thick,postaction={decorate}] (R) |- ($(Cs)-(0,1)$);
\end{tikzpicture}}
\caption{}%
\label{fig:hypergraph}%
\end{subfigure}\hspace{1ex}
\begin{subfigure}{0.32\textwidth}
\centering
   \resizebox{!}{3cm}{ \begin{tikzpicture}
\def\xL{3}
\def\yL{-3}
	\Vertex[color = white, label = I, x = \xL, y=0]{I}
	\Vertex[color = white, label = III]{III}
	\Vertex[color = white, label = II, x = 0, y =\yL]{II}
\Edge[lw = 1pt, Direct, label =~$\mathrm{V}_\mathrm{e}$, position = above](I)(III) 
\Edge[lw = 1pt, Direct, label =~$\mathrm{L}$, position = {right = 1mm}](II)(I)
\Edge[lw = 1pt, Direct, label =~$\mathrm{C}$, position = {left = 1mm}, bend = -30](III)(II) 
\Edge[lw = 1pt,  Direct, label =~$\mathrm{R}$, position = {right = 0.5mm}, bend = 30](III)(II)
\end{tikzpicture}}
\caption{}%
\label{fig:linear_graph}%
\end{subfigure}
\caption{(a) Electrical circuit diagram (b) Hypergraph representation (c) Linear graph representation}%
\label{fig:1}%
\end{figure}

An example RLC circuit is shown in Figure~\ref{fig:circuit} with directed hypergraph representation in Figure~\ref{fig:hypergraph}. The elements are vertices and wires/connections are (hyper)edges.

Since a (one-port) element has two terminals, and current enters one terminal and leaves the other, the above process yields a rather special directed hypergraph captured by the next assumption:
\begin{enumerate}[label = (A\arabic*), start = 3]
	\item \label{A:hypergraph_regular} Every vertex in~$\sH$ is incident to exactly two hyperedges, belonging to the head of one and the tail of the other.
\end{enumerate}
From the circuit diagram perspective, a hypergraph with a vertex of degree zero or one corresponds to an element with zero or one wires connected, while a vertex belonging to two heads or two tails is incompatible with a single current entering one terminal and leaving the other. An element whose two terminals are on the same wire (a short-circuited element) would give a vertex in both the tail and the head of one hyperedge, and is excluded by the requirement~$T \cap H = \emptyset$. In the hypergraph terminology of Section~\ref{sec:preliminaries}, Assumption~\ref{A:hypergraph_regular} states that every vertex has precisely in-degree one and out-degree one (so that, in particular, $\sH$ is $2$-regular).
 
An advantage of this mathematical representation of the circuit diagram is that the drawing easily follows from the circuit diagram. A disadvantage of this representation is that typically a hypergraph which is not a graph is obtained, although an exception is where the circuit diagram has all elements in one loop. 

Now the role of vertices as circuit elements is considered. The voltages and currents of the elements of the electrical circuits, when combined into vectors, are across and through vertex functions~$a, t : \sV \to \mR$ on the hypergraph. Kirchhoff's voltage law and Kirchhoff's current law are then the across and through equations
\begin{equation}\label{eq:circuit_conservation_laws}
C^\top a  = 0 \quad \text{and} \quad M^\top t = 0\,, 
\end{equation} 
respectively, assuming to hold pointwise in time. The next result provides the first ingredient towards existence and uniqueness of solutions to~\eqref{eq:circuit_conservation_laws}.

%
%
\begin{proposition}\label{prop:counting_equations}
Let $\sH=(\sV,\sE,\iota)$ satisfy assumptions~\ref{A:connected} and~\ref{A:hypergraph_regular}. Let $t$ and $a$ denote the vertex functions of currents and voltages, respectively. The equations~\eqref{eq:circuit_conservation_laws} provide precisely
\[
(m-1)+(n-m+1)=n
\]
independent linear equations in the $2n$ unknowns in $a$ and $t$.
\end{proposition}

\begin{proof}
By Lemma~\ref{lem:kernel_dimension_one}, $\rank M = \ell = m-1$. Since $\rank M^\top = \rank M$, Kirchhoff's current law $M^\top t = 0$ imposes $m - 1$ independent linear equations on $t$. 

Similarly, the columns of $C$ form a basis for $\ker M^\top$, which has dimension $n - m + 1$. Thus Kirchhoff's voltage law $C^\top a = 0$ imposes $n - m + 1$ independent linear equations on $a$. Since $a$ and $t$ are disjoint sets of variables, the two systems together yield $(m - 1) + (n - m + 1) = n$ independent linear equations.
\end{proof}

Summarising, Proposition~\ref{prop:counting_equations} provides $n$ linear equations in the $2n$ unknowns. For the remaining $n$ equations, we note that each element~$k$ is assumed to satisfy precisely one of the following conditions:
\begin{enumerate}[label = (\roman*)]
	\item a single constitutive equation relating~$a_k$ and~$t_k$ is given; or
	\item exactly one of~$a_k$ or~$t_k$ is prescribed and the other is {\em a priori} free.
\end{enumerate}
Item (i) corresponds to dissipative or storage elements, and item (ii) refers to independent (ideal) source elements.

Suppose that there are~$n_{\rm c}$ constitutive equations and~$n-n_{\rm c}$ sources. Then~$n - n_{\rm c}$ of the~$2n$ variables are specified, leaving~$2n - (n - n_{\rm c}) = n + n_{\rm c}$ remaining variables and~$n + n_{\rm c}$ equations. Since the constitutive relations of storage elements involve time derivatives, these equations form a differential-algebraic system, and the count is a necessary condition for it to determine~$a$ and~$t$ from the sources and the initial energy states. It is not sufficient, however, as the count is unaffected by, for example, a loop consisting only of capacitors and voltage sources, or a cut-set consisting only of inductors and current sources. Theorem~\ref{thm:linear_realisation} in Section~\ref{sec:state_space} shows that these are exactly the configurations to exclude.

%
%
\begin{example}\label{ex:RLC}
We illustrate the constructions and equation count of this section using the RLC circuit in Figure~\ref{fig:circuit}, with elements=vertices hypergraph~$\sH$ in Figure~\ref{fig:hypergraph}, and elements=edges linear graph~$\sG$ in Figure~\ref{fig:linear_graph}. The linear graph~$\sG$ shall play a greater role in Example~\ref{ex:duality_examples}.
 Ordering the vertices of~$\sH$ as~$(v_1, v_2, v_3, v_4) = (\mathrm{V}_\mathrm{e},\mathrm{L}, \mathrm{C}, \mathrm{R})$ and the hyperedges as~$(e_1, e_2, e_3)$, the incidence matrix of~$\sH$ is
\begin{equation}\label{eq:M_RLC}
M = \bpm{1 & 0 & -1 \\ -1 & 1 & 0 \\ 0 & -1 & 1 \\ 0 & -1 & 1}\,.    
\end{equation}
Let
\[
a = \bpm{a_{\mathrm{V}_\mathrm{e}} \\ a_\mathrm{L} \\ a_\mathrm{C} \\ a_\mathrm{R}} \quad \text{and} \quad t = \bpm{t_{\mathrm{V}_\mathrm{e}} \\ t_\mathrm{L} \\ t_\mathrm{C} \\ t_\mathrm{R}}\,,
\]
denote the across (voltage) and through (current) vertex functions on~$\sH$, respectively. Since~$n = 4$ and~$m = 3$, we have~$\dim\ker M^\top = n - m + 1 = 2$. Choosing a basis for~$\ker M^\top$ yields the vertex cycle matrix
\begin{equation}\label{eq:C_RLC}
C = \bpm{1 & 0 \\ 1 & 0 \\ 1 & -1 \\ 0 & 1}\,,
\end{equation}
whose columns correspond to the two independent loops source--$L$--$C$ and $C$--$R$ of the circuit. (In the drawing of~$\sG$ in Figure~\ref{fig:linear_graph} these are its two bounded faces, and the unbounded face yields the linearly dependent vector~$(-1, -1, 0, -1)^\top$, the negative sum of the two columns of~$C$. No drawing is needed to find~$C$, however.) Kirchhoff's voltage law~$C^\top a = 0$ therefore imposes the~$n - m + 1 = 2$ independent across equations
\[
a_{\mathrm{V}_\mathrm{e}} + a_{\mathrm{L}} + a_\mathrm{C} = 0 \quad \text{and} \quad -a_{\mathrm{C}} + a_{\mathrm{R}} = 0\,.
\]
Similarly, Kirchhoff's current law~$M^\top t = 0$ reads
\[
\bpm{1 & -1 & 0 & 0 \\ 0 & 1 & -1 & -1 \\ -1 & 0 & 1 & 1}\bpm{t_{\mathrm{V}_\mathrm{e}} \\ t_\mathrm{L} \\ t_\mathrm{C} \\ t_\mathrm{R}} = 0\,,
\]
giving~$t_{\mathrm{V}_\mathrm{e}} = t_\mathrm{L}$, $t_\mathrm{L} = t_\mathrm{C} + t_\mathrm{R}$, and~$t_{\mathrm{V}_\mathrm{e}} = t_\mathrm{C} + t_\mathrm{R}$, of which~$m - 1 = 2$ are linearly independent.

In accordance with Proposition~\ref{prop:counting_equations}, Kirchhoff's laws provide~$(m-1) + (n-m+1) = 4$ independent linear equations in the~$2n = 8$ unknowns in~$a$ and~$t$. Together with~$n_{\rm c} = 3$ constitutive relations for the passive~$R, L, C$ elements and~$n - n_{\rm c} = 1$ prescribed source variable ($a_{\mathrm{V}_\mathrm{e}}$), we obtain~$n + n_{\rm c} = 7$ equations in~$7$ remaining unknowns. Example~\ref{ex:RLC_realisation} to come shows that they determine an explicit state-space system, and that this fails if the voltage source is replaced by a current source. \hfill $\square$
\end{example}

\subsection{Other energy domains}

Seeking to generalise the hypergraph construction above to other energy domains, we comment that nothing above is specific to electrical circuits. Indeed, the construction needs one-port elements, each with a power-conjugate pair~$(a_k,t_k)$ whose product is the power absorbed by the element, together with a junction structure obeying the two conservation laws. In translational and rotational mechanics, fluid and thermal systems these are supplied by the standard system analogies~\cite{firestone1933new,trent1955isomorphisms,rowell1997system,desilva2022modeling}, also summarised in~\cite{guiver2024energy}. Recall that, in the {\em mobility analogy}, which we use for mechanical systems, the across variable is a velocity difference, the through variable is a force, and a hyperedge is a point of common velocity (a rigid junction). The fixed inertial frame, for example a wall, is the ground hyperedge. A mass, which stores kinetic energy, has one terminal on its own junction and the other on the ground hyperedge, since Newton's second law refers to absolute velocity.  This is consistent with the observation in~\cite{willems2010terminals} that, in mechanics, a mass on its own is not a port; here, the ground hyperedge supplies its second terminal. (A mass with two free terminals is an inerter~\cite{smith2002synthesis}.)

\begin{example}\label{ex:msd}
Consider a mass~$\mathrm{m}$ attached to a wall by a spring~$\mathrm{k}$ and a damper~$\mathrm{c}$ in parallel, and driven by an external force~$\mathrm{F}$, as in Figure~\ref{fig:msd}.

\begin{figure}[h!]
\centering
\begin{subfigure}{0.33\textwidth}
\centering
\resizebox{!}{2.6cm}{\begin{tikzpicture}
  \fill[pattern=north east lines] (-0.3,-0.2) rectangle (0,2.2);
  \draw[thick] (0,-0.2) -- (0,2.2);
  \draw[thick] (2.6,0.3) rectangle (3.8,1.7);
  \node at (3.2,1.0) {$\mathrm{m}$};
  \draw[thick] (0,1.4) -- (0.5,1.4);
  \draw[thick,decorate,decoration={zigzag,segment length=5pt,amplitude=4pt}] (0.5,1.4) -- (2.1,1.4);
  \draw[thick] (2.1,1.4) -- (2.6,1.4);
  \node[above] at (1.3,1.55) {$\mathrm{k}$};
  \draw[thick] (0,0.6) -- (1.0,0.6);
  \draw[thick] (1.0,0.35) -- (1.0,0.85);
  \draw[thick] (0.85,0.3) -- (1.6,0.3);
  \draw[thick] (0.85,0.9) -- (1.6,0.9);
  \draw[thick] (1.6,0.3) -- (1.6,0.9);
  \draw[thick] (1.6,0.6) -- (2.6,0.6);
  \node[below] at (1.3,0.25) {$\mathrm{c}$};
  \draw[-latex,very thick] (3.8,1.0) -- (4.7,1.0) node[right] {$\mathrm{F}$};
  \draw[-latex] (3.0,1.95) -- (3.6,1.95) node[right] {$\mathrm{v}$};
\end{tikzpicture}}
\caption{}
\label{fig:msd}
\end{subfigure}\hspace{1ex}%
\begin{subfigure}{0.33\textwidth}
\centering
\resizebox{!}{2.6cm}{\begin{tikzpicture}
  \node[circle, fill = black, draw, inner sep=1.5pt, label=left:{$v_{\mathrm{s}}$}] (S) at (0,1) {};
  \node[circle, fill = black, draw, inner sep=1.5pt, label=left:{$v_{\mathrm{m}}$}] (Mv) at (1.5,1) {};
  \node[circle, fill = black, draw, inner sep=1.5pt, label=left:{$v_{\mathrm{k}}$}] (K) at (2.5,1) {};
  \node[circle, fill = black, draw, inner sep=1.5pt, label=left:{$v_{\mathrm{c}}$}] (D) at (3.5,1) {};
  \draw[thick] (S) -- (0,2) -- (3.5,2);
  \foreach \v in {Mv,K,D} {\draw[thick,-latex] (\v |- 0,2) -- (\v);}
  \node[above] at (1.75,2) {$e_1$ (junction, velocity $v$)};
  \draw[thick] (3.5,0) -- (0,0);
  \draw[thick,-latex] (0,0) -- (S);
  \foreach \v in {Mv,K,D} {\draw[thick] (\v) -- (\v |- 0,0);}
  \node[below] at (1.75,0) {$e_0$ (wall, ground)};
\end{tikzpicture}}
\caption{}
\label{fig:msd_hypergraph}
\end{subfigure}\hspace{1ex}%
\begin{subfigure}{0.3\textwidth}
\centering
\resizebox{!}{2.6cm}{\begin{tikzpicture}
	\node[circle, draw, minimum size=16pt, inner sep=1pt, label={[font=\scriptsize]above:velocity~$v$}] (E1) at (0,2) {$e_1$};
	\node[circle, draw, minimum size=16pt, inner sep=1pt, label={[font=\scriptsize]below:ground}] (E0) at (0,0) {$e_0$};
	\draw[thick,-latex] (E1) to[bend right=80] node[left] {$\mathrm{F}$} (E0);
	\draw[thick,-latex] (E0) to[bend left=28] node[fill=white, inner sep=1pt] {\scriptsize $\mathrm{m}$} (E1);
	\draw[thick,-latex] (E0) to[bend right=28] node[fill=white, inner sep=1pt] {\scriptsize $\mathrm{k}$} (E1);
	\draw[thick,-latex] (E0) to[bend right=80] node[right] {$\mathrm{c}$} (E1);
\end{tikzpicture}}
\caption{}
\label{fig:msd_graph}
\end{subfigure}
\caption{(a) Mass--spring--damper attached to a wall and driven by a force~$\mathrm{F}$ (b) Elements=vertices hypergraph under the mobility analogy (c) Its vertex--edge dual, the elements=edges linear graph, whose vertices are the hyperedges~$e_1, e_0$ of~(b) and whose edges are the elements.}
\label{fig:msd_all}
\end{figure}
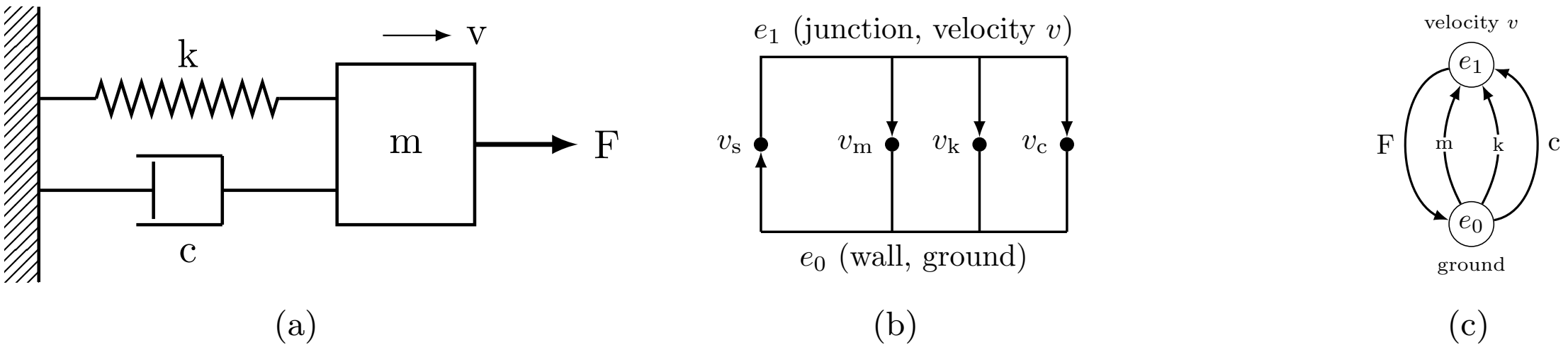

We consider a hypergraph representation of the mechanical system in Figure~\ref{fig:msd}. Its vertex-edge dual, which is the familiar linear graph representation, is described in Example~\ref{ex:duality_examples}. Under the mobility analogy there are~$n = 4$ elements, namely the force source, mass, spring and damper, with vertices~$(v_{\mathrm{s}}, v_{\mathrm{m}}, v_{\mathrm{k}}, v_{\mathrm{c}})$. There are~$m = 2$ hyperedges: the junction~$e_1$, at which the four elements share the velocity of the mass, and the wall~$e_0$, which is the ground hyperedge. Each element touches both, so both hyperedges contain all four vertices (Figure~\ref{fig:msd_hypergraph}). We orient the force source so that its force acts on the junction, and the three passive elements so that force flows from the junction to the wall. Ordering the hyperedges as~$(e_1, e_0)$ yields
\begin{equation}\label{eq:M_C_msd}
M = \bpm{1 & -1 \\ -1 & 1 \\ -1 & 1 \\ -1 & 1}\,, \qquad
C = \bpm{1 & 1 & 1 \\ 1 & 0 & 0 \\ 0 & 1 & 0 \\ 0 & 0 & 1}\,,
\end{equation}
so that~$\ell = 1 = m-1$ and~$C \in \mR^{4 \times 3}$, in accordance with Lemma~\ref{lem:kernel_dimension_one}. The through law~$M^\top t = 0$ is the force balance at the junction,
\[
t_{\mathrm{s}} = t_{\mathrm{m}} + t_{\mathrm{k}} + t_{\mathrm{c}}\,,
\]
and the across law~$C^\top a = 0$ states that the mass, spring and damper share one velocity,
\[
a_{\mathrm{m}} = a_{\mathrm{k}} = a_{\mathrm{c}} = -a_{\mathrm{s}}\,.
\]
In accordance with Proposition~\ref{prop:counting_equations}, these are~$(m-1) + (n-m+1) = 1 + 3 = 4 = n$ independent linear equations. As in Example~\ref{ex:RLC}, the remaining equations are the constitutive relations of the four elements. Under the mobility analogy, the mass plays the role of a capacitor and the spring that of an inductor, while the damper plays the role of a resistor. The resulting state-space system is derived in Example~\ref{ex:msd_realisation}, and the impedance analogy, which interchanges through and across variables, is revisited in Example~\ref{ex:impedance'}. \hfill $\square$
\end{example}
%
%

\section{Hypergraph duality}\label{sec:duality}

In this section we show how the familiar linear graphs of system dynamics arise from the elements=vertices hypergraph by duality. We first recap linear graphs (Section~\ref{sec:linear_graphs}) and their edge-face duals (Section~\ref{sec:edge-face-duality}), which is the only place in the paper where planarity is needed. The main result is Proposition~\ref{prop:duality} which, briefly, states that the elements=edges linear graph of a physical system is the vertex-edge dual of its elements=vertices hypergraph, and the two have the same through and across functions.

\subsection{Linear graphs for system dynamics}\label{sec:linear_graphs}

The {\em linear graph} approach to system dynamics represents the arrangement of one-port components as edges of a finite directed graph without self-loops, and with possibly multiple edges between the same pair of vertices.  In the context of electrical circuits, the elements of the circuit, represented by edges of the graph, are connected to vertices when the elements are connected by wires. The edges obtain an orientation from the voltage arrows drawn in the circuit diagram, which we take to point from the~$-$ to the~$+$ terminal of each element. With associated reference directions this is against the assumed direction of current through the element, and it is the convention used in Figure~\ref{fig:linear_graph}. Such a construction is presently called the {\em elements=edges graph}. The reader is referred to, for example,~\cite[Section 2.1]{rowell1997system} or~\cite{desilva2022modeling} for engineering treatments of linear graphs for system dynamics, as well as the older works~\cite{koenig1967analysis,blackwell1968mathematical,ccc1972analysis}.

An advantage of the linear graph representation is that a graph (rather than a hypergraph) is always obtained, since the condition that each element has two terminals translates into each edge being incident to two vertices, and so is an edge rather than a hyperedge. However, a multigraph is typically obtained because parallel elements in an electrical circuit diagram  translate into distinct edges which have the same vertex set. 

One disadvantage of the elements=edges graph is that it is arguably trickier to construct from the electrical circuit diagram than the elements=vertices hypergraph of Section~\ref{sec:modelling_hypergraph}. Another disadvantage is that there is seemingly no graph-theoretic treatment of transducers --- two-port energy-converting elements --- in the linear graph framework. This limitation is one of the primary motivations for the current work, and is addressed with the transducers introduced in Section~\ref{sec:transducers}.

%
%
A linear graph is a special case of a directed hypergraph, so the definitions of Section~\ref{sec:preliminaries} apply to it directly. Writing~$M_\sG$ for its incidence matrix and~$B_\sG$ for an edge cycle matrix (columns forming a basis of the cycle space~$\ker M_\sG$), the circuit's currents and voltages form a through edge and across edge function, denoted $t$ and $a$, respectively, which satisfy
\[ M_\sG t = 0 \quad \text{and} \quad  B_\sG^\top a = 0\,.\]
These are Kirchhoff's current law at each node, and Kirchhoff's voltage law around each loop of a cycle basis, respectively. 
A cycle basis may be obtained from the fundamental cycles of any spanning tree, or directly by linear algebra, and no planarity is required. When~$\sG$ is drawn in the plane, the bounded faces provide one particular cycle basis.

\subsection{Edge-face duality}\label{sec:edge-face-duality}

We note that this is the only part of the paper in which planarity is used. Let~$\sG = (\sV, \sE, \iota)$ denote a connected graph with no self-loops, $n_\sG$ vertices and $m_\sG$ edges, which is {\em plane} (that is, planar and with a fixed drawing in the plane without crossing edges) and {\em bridgeless} (there are no edges present whose removal disconnects~$\sG$). By Euler's formula for connected plane graphs (see, for example~\cite[Theorem 15, p.\ 22]{MR1633290}), $\sG$ has $m_\sG - n_\sG + 2$ faces, including the unbounded face. We let~$F$ denote the~$(m_\sG-n_\sG+2) \times m_\sG$ face matrix, given by
\begin{align*}
F_{ij}&=1 & & \text{if edge~$j$ bounds face~$i$ and is oriented counter-clockwise with respect to the face,} \\
F_{ij}&=-1 & &\text{if edge~$j$ bounds face~$i$ and is oriented clockwise, and} \\
F_{ij}&=0 & &\text{if edge~$j$ does not bound face~$i$.}
\end{align*}
Here oriented counter-clockwise means that the face is on the left of the edge as it is traversed along the direction of the arrow, and oriented clockwise means the face is on the right of the edge. Bridgelessness guarantees that every edge bounds two distinct faces, so that~$F$ is well defined. The rows of~$F$ span the cycle space~$\ker M_\sG$, and any one of them is minus the sum of the others. Hence, for a plane bridgeless graph, the across condition of Section~\ref{sec:linear_graphs} may equivalently be written as
\begin{equation}\label{eq:graph_across}
 F a = 0 \quad \iff \quad B_\sG^\top a = 0\,.
\end{equation}

Since each edge bounds exactly two faces, and with opposite orientation, the face matrix~$F$ is itself the incidence matrix of a graph, called the {\em edge-face dual graph}~$\sG^\ast$. From a drawing of the graph, we can obtain a drawing of the edge-face dual graph as follows: in each face draw a dual vertex and connect dual vertices by a dual edge if the corresponding (primal) faces share a (primal) edge. The dual~$\sG^\ast$ depends on the drawing, not only on~$\sG$. With the orientation convention above, each dual edge crosses its primal edge from left to right, so the face matrix of~$\sG^\ast$ (for the induced drawing) is~$-M_\sG$, up to the ordering of rows. In other words, $\sG^{\ast\ast}$ is equal to~$\sG$ with every edge reversed.
%
%
\begin{lemma}\label{lem:edge_face_swap}
Let~$\sG$ be a connected, plane, bridgeless graph without self-loops, with edge-face dual~$\sG^\ast$. An edge function is through (respectively, across) on~$\sG^\ast$ if, and only if, it is across (respectively, through) on~$\sG$.
\end{lemma}

\begin{proof}
An edge function~$t$ is through on~$\sG^\ast$ if, and only if, $Ft = 0$, that is, $t$ is orthogonal to {rowspace} $F = \ker M_\sG$. By Lemma~\ref{lem:fundamental_subspaces} this holds if, and only if, $t \in \image M_\sG^\top$, so~$t$ is across on~$\sG$. Similarly, $a$ is across on~$\sG^\ast$ if, and only if, $a \in \image F^\top = \ker M_\sG$, that is, $a$ is through on~$\sG$.
\end{proof}

In particular, the edge-face dual is another mathematical representation of an electrical circuit diagram, dual to the elements=edges graph in the sense that the roles of voltages and currents as across and through variables are interchanged.

\subsection{Vertex-edge duality and a duality relationship}\label{sec:vertex_edge_duality}

There are several notions of duality for graphs and hypergraphs, for instance the edge-face (geometric) dual of a plane graph in Section~\ref{sec:edge-face-duality}, and the dual of a matroid. The one we need is the classical dual hypergraph of Berge~\cite[Chapter~1]{MR1013569}, which interchanges the roles of vertices and hyperedges, here applied to directed hypergraphs. Identifying a directed hypergraph~$\sH = (\sV,\sE,M)$ with its incidence matrix~$M$, the hypergraph with incidence matrix~$M^\top$ is called the {\em vertex-edge dual}, $\sH^\top = (\sE,\sV,M^\top)$. Its hyperedges are the vertices of~$\sH$, so it is a directed hypergraph in the sense of Section~\ref{sec:preliminaries} precisely when every column of~$M^\top$ contains at least one~$1$ and at least one~$-1$, that is, when every vertex of~$\sH$ has in-degree and out-degree at least one.

Note that the vertex-edge dual~$\sH^\top$ differs from the {\em line graph}~$L(\sH)$ of a hypergraph~\cite[Chapter~1]{MR1013569}. While both constructions take the hyperedges of~$\sH$ as vertices, $L(\sH)$ is an undirected simple graph in which two vertices are adjacent whenever their corresponding hyperedges intersect, whereas~$\sH^\top$ retains edge orientations and parallel edges (multiedges). These features are essential for representing parallel circuit elements distinctly in~$\sG$.

The following lemma records what vertex-edge duality does to through and across functions. For clarity, it is a statement about directed hypergraphs alone, and makes no reference to circuits.

\begin{lemma}\label{lem:vertex_edge_duality}
Let~$\sH$ be a directed hypergraph with incidence matrix~$M \in \mR^{n \times m}$, in which every vertex has in-degree and out-degree at least one, so that the vertex-edge dual~$\sH^\top$ is a directed hypergraph. The following statements hold.
\begin{enumerate}[label = {\rm (\roman*)}]
    \item \label{ls:lem_double_dual} $(\sH^\top)^\top = \sH$.
    \item \label{ls:lem_through_across} A function~$t \in \mR^n$ (respectively, $a \in \mR^n$) is a through (respectively, across) vertex function on~$\sH$ if, and only if, it is a through (respectively, across) edge function on~$\sH^\top$. In particular, any vertex cycle matrix~$C$ of~$\sH$ is an edge cycle matrix of~$\sH^\top$.
    \item \label{ls:lem_regular} If~$\sH$ is $2$-regular, then~$\sH^\top$ is a directed graph without self-loops, possibly with multiple edges. Moreover, $\sH^\top$ is connected if, and only if, $\sH$ is connected.
\end{enumerate}
\end{lemma}

\begin{proof}
\ref{ls:lem_double_dual} Every hyperedge of~$\sH$ has nonempty tail and head, so every vertex of~$\sH^\top$ has in-degree and out-degree at least one, and~$(\sH^\top)^\top$ is defined. Its incidence matrix is~$(M^\top)^\top = M$.

\ref{ls:lem_through_across} The incidence matrix of~$\sH^\top$ is~$M^\top$. By~\eqref{eq:through_function_vertex} and~\eqref{eq:through_function_edge}, both the through vertex condition on~$\sH$ and the through edge condition on~$\sH^\top$ read~$M^\top t = 0$. By definition, $a$ is an across vertex function on~$\sH$ if, and only if, $a \in \image M$, and an across edge function on~$\sH^\top$ if, and only if, $a \in \image\big( (M^\top)^\top\big) = \image M$. The final claim holds because the columns of~$C$ form a basis of~$\ker M^\top$, which is the cycle space of~$\sH^\top$.

\ref{ls:lem_regular} If~$\sH$ is $2$-regular, then each row of~$M$, that is, each column of~$M^\top$, contains exactly one~$1$ and one~$-1$. So every hyperedge of~$\sH^\top$ has exactly one tail vertex and one head vertex, which are distinct. In particular, every hyperedge of~$\sH^\top$ is in fact an edge, and none is a self-loop, so~$\sH^\top$ is a directed graph. (Two vertices of~$\sH$ may belong to the same pair of hyperedges, so~$\sH^\top$ may have multiple edges.) An alternating sequence of incident vertices and hyperedges in~$\sH$ is the same thing as an alternating sequence of incident hyperedges and vertices in~$\sH^\top$. Since no vertex of~$\sH$ is isolated and no hyperedge is empty, the two notions of connectedness coincide.
\end{proof}

%
%
For the next result, observe that~\ref{A:connected}--\ref{A:hypergraph_regular} are not restricted to electrical circuits and may be interpreted in any energy domain, with wires read as junctions and current as the through variable. In view of Lemma~\ref{lem:vertex_edge_duality}, the main contribution of the next result is its first statement, namely that the graph obtained from~$\sH$ by vertex-edge duality equals the elements=edges graph that would be drawn directly from the physical system. The remaining statements then follow from Lemma~\ref{lem:vertex_edge_duality}.

\begin{proposition}\label{prop:duality}
Consider a physical system satisfying~\ref{A:connected}--\ref{A:hypergraph_regular}, with elements=vertices hypergraph representation~$\sH = (\sV_{\sH}, \sE_{\sH}, \iota_{\sH})$ with~$n$ vertices, and elements=edges linear graph representation~$\sG = (\sV_{\sG}, \sE_{\sG}, \iota_{\sG})$, the latter oriented as in Section~\ref{sec:linear_graphs}. Up to a labelling of vertices and (hyper)edges, the following statements hold:
\begin{enumerate}[label = {\rm (\roman*)}]
    \item \label{ls:dual_hypergraph} The vertex-edge dual~$\sH^\top$ of~$\sH$ equals the elements=edges graph~$\sG$.
    \item \label{ls:dual_graph} The vertex-edge dual~$\sG^\top$ of~$\sG$ equals the elements=vertices hypergraph~$\sH$.
    \item \label{ls:dual_through_across} A function~$t \in \mR^n$ (respectively, $a \in \mR^n$) is a through (respectively, across) vertex function on~$\sH$ if, and only if, under the vertex-edge identification of~\ref{ls:dual_hypergraph}, it is a through (respectively, across) edge function on~$\sG$.
\end{enumerate}
\end{proposition}

Before giving the proof of Proposition~\ref{prop:duality}, some remarks are in order.

\begin{remark}\label{rem:duality_remarks}
\begin{enumerate}[label = (\alph*)]
\item {\em Planarity.} \; Planarity plays no role in Proposition~\ref{prop:duality}, as the proof uses only the incidence structure.
\item {\em Orientation.} \; In~$\sH^\top$ the edge corresponding to element~$i$ runs from the junction at which its through variable leaves to the junction at which it enters, that is, against the assumed direction of the through variable. This is the orientation convention for~$\sG$ fixed in Section~\ref{sec:linear_graphs}. If~$\sG$ is instead drawn with arrows along the through variable, then~$\sH^\top$ is~$\sG$ with every edge reversed, so that~$M_\sG = -M^\top$. Since~$\ker$ and~$\image$ are unchanged by~$M \mapsto -M$, statement~\ref{ls:dual_through_across} holds under either convention.
\item By Lemma~\ref{lem:vertex_edge_duality}\ref{ls:lem_through_across}, the vertex cycle matrix~$C$ of~$\sH$ is an edge cycle matrix of~$\sG$, so~$B_\sG = C$ may be taken throughout. In particular, the across law (Kirchhoff's voltage law, for circuits) is the same equation~$C^\top a = 0$ in both pictures.
\end{enumerate}
\end{remark}

\begin{proof}[Proof of Proposition~\ref{prop:duality}]
Let~$M$ denote the~$n \times m$ incidence matrix of~$\sH$, where~$n = |\sV_{\sH}|$ is the number of elements and~$m = |\sE_{\sH}|$ is the number of junctions (wires, for circuits). By definition, the vertex-edge dual~$\sH^\top = (\sE_{\sH}, \sV_{\sH}, M^\top)$ has~$m \times n$ incidence matrix~$M^\top$.

\ref{ls:dual_hypergraph} \; We first show that~$\sH^\top$ coincides with the elements=edges graph~$\sG$. In the system diagram (for example, a circuit diagram), each element~$i \in \{1, \ldots, n\}$ is a one-port element connected to two distinct junctions~$j, k \in \{1, \ldots, m\}$ ($j \neq k$), with its through variable entering element~$i$ from junction~$j$ and leaving element~$i$ into junction~$k$.

In the elements=vertices hypergraph~$\sH$, element~$i$ is represented by vertex~$i$, which by Assumption~\ref{A:hypergraph_regular} belongs to the head of hyperedge~$j$ ($i \in H_j$, so hyperedge~$j$ ends at vertex~$i$) and the tail of hyperedge~$k$ ($i \in T_k$, so hyperedge~$k$ starts at vertex~$i$). By definition of the incidence matrix~$M$, the nonzero entries in row~$i$ of~$M$ are precisely
\[
M_{ij} = -1 \quad \text{and} \quad M_{ik} = 1\,.
\]
Transposing~$M$ yields~$(M^\top)_{ji} = -1$ and~$(M^\top)_{ki} = 1$, with all other entries in column~$i$ of~$M^\top$ equal to zero. Thus, in~$\sH^\top$, each~$i \in \{1, \ldots, n\}$ is a directed edge (not a hyperedge) starting at vertex~$k$ and ending at vertex~$j$. Since~$i, j, k$ were arbitrary, the incidence structure of~$\sH^\top$ matches that of~$\sG$ under the identification of junctions with vertices~$\sV_{\sG}$ and elements with edges~$\sE_{\sG}$. The orientations agree as well, because in~$\sG$ the edge of element~$i$ points from the junction at which its through variable leaves (junction~$k$) to the junction at which it enters (junction~$j$), by the convention of Section~\ref{sec:linear_graphs}. By Lemma~\ref{lem:vertex_edge_duality}\ref{ls:lem_regular} and assumptions~\ref{A:connected} and~\ref{A:hypergraph_regular}, $\sH^\top$ is moreover a connected directed graph without self-loops. We conclude that~$\sH^\top = \sG$ as linear graphs.

\ref{ls:dual_graph} and~\ref{ls:dual_through_across} \; These follow from~\ref{ls:dual_hypergraph} and Lemma~\ref{lem:vertex_edge_duality}\ref{ls:lem_double_dual} and~\ref{ls:lem_through_across}, respectively.
\end{proof}

%
%
\begin{example}[Examples~\ref{ex:RLC} and~\ref{ex:msd}, continued]\label{ex:duality_examples}
{\em (a) RLC circuit.} The transpose of the incidence matrix~\eqref{eq:M_RLC},
\[
M^\top = \bpm{1 & -1 & 0 & 0 \\ 0 & 1 & -1 & -1 \\ -1 & 0 & 1 & 1}\,,
\]
is precisely the incidence matrix of the linear graph~$\sG$ in Figure~\ref{fig:linear_graph}, identifying the hyperedges~$e_1, e_2, e_3$ of~$\sH$ with the vertices~$\mathrm{I}, \mathrm{II}, \mathrm{III}$ of~$\sG$, respectively, as asserted by Proposition~\ref{prop:duality}\ref{ls:dual_hypergraph}. By Remark~\ref{rem:duality_remarks}(c), the vertex cycle matrix~\eqref{eq:C_RLC} is an edge cycle matrix of~$\sG$; its columns are the two bounded faces of the drawing in Figure~\ref{fig:linear_graph}, although no drawing is needed to find them.
 
{\em (b) Mass--spring--damper.} For the incidence matrix in~\eqref{eq:M_C_msd},
\[
M^\top = \bpm{1 & -1 & -1 & -1 \\ -1 & 1 & 1 & 1}\,,
\]
which is the incidence matrix of the familiar linear graph with two vertices, the junction~$e_1$ and the ground~$e_0$, joined by four parallel edges (Figure~\ref{fig:msd_graph}); compare~\cite[Figure~4.2]{guiver2024energy}. The source edge runs from~$e_1$ to~$e_0$ and the three passive edges from~$e_0$ to~$e_1$, in accordance with the orientation convention of Section~\ref{sec:linear_graphs}. The columns of~$C$ in~\eqref{eq:M_C_msd} are the three loops formed by the source and each passive element. In the hypergraph~$\sH$, the same structure appears as two hyperedges, each containing every element: four parallel edges of~$\sG$ become two hyperedges of~$\sH$, and conversely. \hfill $\square$
\end{example}
The remainder of the paper develops two further topics, which are: state-space equations derived from hypergraph models (Section~\ref{sec:state_space}), and; the treatment of transducers (Section~\ref{sec:transducers}). 
%
%
\section{State-space realisations from hypergraphs}\label{sec:state_space}

We investigate when the conservation laws~\eqref{eq:circuit_conservation_laws}, together with the element constitutive relations, determine an explicit state-space system. The main result, Theorem~\ref{thm:linear_realisation}, shows that for linear dissipators the question is governed by a single linear map between two spaces of the same dimension, and gives a purely topological condition for this map to be invertible. Coordinates, and hence any choice of grounded hyperedge or cycle basis, enter only when the resulting state-space system is computed (Section~\ref{sec:coordinates}).

Throughout this section~$\sH = (\sV,\sE,\iota)$ is an elements=vertices hypergraph with incidence matrix~$M \in \mR^{n\times m}$, vertex cycle matrix~$C$, and through and across spaces~$\mathcal{T}$ and~$\mathcal{A}$, as in Section~\ref{sec:preliminaries}. Recall from Lemma~\ref{lem:fundamental_subspaces} that~$\mathcal{A} = \mathcal{T}^\perp$, so that the dimension count~\eqref{eq:dimension_count} holds; this is what makes the problems below square.

 For a vector~$w \in \mR^n$ and a set of vertices~$S \subseteq \sV$ we write~$w_S \in \mR^{|S|}$ for the restriction of~$w$ to~$S$, and~$M_S$ and~$C_S$ for the submatrices of~$M$ and~$C$ formed by the rows indexed by~$S$.

\subsection{Element types and the instantaneous problem}\label{sec:element_classes}
We partition the vertex set into the disjoint subsets
\[
\sV = \sV_{{\rm S},a} \sqcup \sV_{{\rm S},t} \sqcup \sV_{\mathrm{C}} \sqcup \sV_{\mathrm{L}} \sqcup \sV_{\mathrm{D}}\,,
\]
with cardinalities~$n_{{\rm S},a}$, $n_{{\rm S},t}$, $n_{\mathrm{C}}$, $n_{\mathrm{L}}$ and~$n_{\mathrm{D}}$, respectively, according to the following element types.
\begin{enumerate}[label = (\roman*)]
    \item {\em Across sources}~$\sV_{{\rm S},a}$ (e.g.\ voltage sources): $a_{{\rm S},a} = u_a$ is prescribed and~$t_{{\rm S},a}$ is free.
    \item {\em Through sources}~$\sV_{{\rm S},t}$ (e.g.\ current sources): $t_{{\rm S},t} = u_t$ is prescribed and~$a_{{\rm S},t}$ is free.
    \item {\em Across-accumulators}~$\sV_{\mathrm{C}}$ (e.g.\ capacitors), with energy state~$q \in \mR^{n_{\mathrm{C}}}$, Hamiltonian~$H_\mathrm{C} : \mR^{n_{\mathrm{C}}} \to \mR$ and
    \[ a_{\mathrm{C}} = \nabla H_\mathrm{C}(q)\,, \qquad \dot q = t_\mathrm{C}\,. \]
    \item {\em Through-accumulators}~$\sV_{\mathrm{L}}$ (e.g.\ inductors), with energy state~$\phi \in \mR^{n_{\mathrm{L}}}$, Hamiltonian~$H_\mathrm{L} : \mR^{n_{\mathrm{L}}} \to \mR$ and
    \[ t_\mathrm{L} = \nabla H_\mathrm{L}(\phi)\,, \qquad \dot \phi = a_{\mathrm{L}}\,. \]
    \item {\em Dissipators}~$\sV_{\mathrm{D}}$ (e.g.\ resistors), with static constitutive relation
    \[ a_{\mathrm{D}} = r(t_{\mathrm{D}})\,, \qquad r : \mR^{n_{\mathrm{D}}} \to \mR^{n_{\mathrm{D}}} \ \text{continuous.} \]
    The {\em linear case} is~$r(\xi) = R\xi$ with~$R \in \mR^{n_{\mathrm{D}} \times n_{\mathrm{D}}}$.
\end{enumerate}
The Hamiltonians are assumed continuously differentiable with locally Lipschitz gradients. We set
\[
x := \bpm{q \\ \phi} \in \mR^{n_x}\,, \quad H(x) := H_\mathrm{C}(q) + H_\mathrm{L}(\phi)\,, \quad e := \nabla H(x) = \bpm{e_{\mathrm{C}} \\ e_{\mathrm{L}}} := \bpm{\nabla H_\mathrm{C}(q) \\ \nabla H_\mathrm{L}(\phi)}\,, \quad u := \bpm{u_a \\ u_t}\,,
\]
where~$n_x := n_{\mathrm{C}} + n_{\mathrm{L}}$, and we call~$e$ the {\em co-energy variables}. The state~$x$ collects the energy variables of the storage elements: the charges~$q$ of the across-accumulators and the fluxes~$\phi$ of the through-accumulators (in the mechanical setting of Example~\ref{ex:msd}, the momentum of the mass and the extension of the spring). These are the only variables with memory, that is, their present values depend on the past through~$\dot x$, whereas, for given~$x$ and~$u$, all other element variables are fixed instantaneously by the conservation laws and the static constitutive relations. That the energy variables of storage elements are natural state variables of lumped networks is classical~\cite{rowell1997system,desilva2022modeling}. The number of {\em independent} such variables, known in circuit theory as the order of complexity, can be smaller than~$n_x$. This happens precisely when storage elements form loops or cut-sets, on their own or together with sources of the same type, and is the situation we shall ultimately exclude.

As source outputs we take
\[
y := -\bpm{t_{{\rm S},a} \\ a_{{\rm S},t}}\,.
\]
The minus sign means that~$u^\top y$ is the power {\em delivered} by the sources.

\begin{remark}[Sign convention]\label{rem:sign_convention}
We use associated reference directions: for every element~$k$ the product~$a_k t_k$ is the power {\em absorbed} by element~$k$. Since~$\mathcal{A}$ is a linear subspace, replacing~$a$ by~$-a$ does not change which vectors are across vectors. Consequently, writing~$a = Mv$ or~$a = -Mv$ in terms of hyperedge potentials~$v$ is immaterial for~\eqref{eq:circuit_conservation_laws}. What the convention fixes is the signs in the constitutive relations above: with it,
\[ a_{\mathrm{C}}^\top t_\mathrm{C} = \frac{\rd}{\rd t}H_\mathrm{C}(q), \quad a_{\mathrm{L}}^\top t_\mathrm{L} = \frac{\rd}{\rd t}H_\mathrm{L}(\phi), \quad \text{and} \quad a_{\mathrm{D}}^\top t_{\mathrm{D}} = t_{\mathrm{D}}^\top r(t_{\mathrm{D}})\,,\]
are the powers absorbed by the respective elements. The positivity assumptions on~$r$ below then say that dissipators absorb power. If potentials are used, then the matching choice is~$a := -Mv$ (a voltage drop in the direction of the current).
\end{remark}

We are now in position to state the \emph{instantaneous problem}. Fix a state~$x$ and an input~$u$, so that~$e = \nabla H(x)$ is known. Each element then contributes exactly one condition: either its across variable is known, or its through variable is known, or (for dissipators) the two are related. Accordingly, we abbreviate
\[
\sV_a := \sV_{\mathrm{C}} \sqcup \sV_{{\rm S},a} \quad \text{(known across variables)}\,, \qquad \sV_t := \sV_{\mathrm{L}} \sqcup \sV_{{\rm S},t} \quad \text{(known through variables)}\,,
\]
so that~$\sV = \sV_a \sqcup \sV_t \sqcup \sV_{\mathrm{D}}$. The conservation laws and constitutive relations at the given instant are then equivalent to the problem
\begin{equation}\label{eq:dae_coordinate_free}
\text{determine } t \in \mathcal{T},\ a \in \mathcal{A} \text{ with } t_{\sV_t} = \bpm{e_{\mathrm{L}} \\ u_t}\,,\quad a_{\sV_a} = \bpm{e_{\mathrm{C}} \\ u_a}\,,\quad a_{\mathrm{D}} = r(t_{\mathrm{D}})\,,
\end{equation}
together with the read-off relations
\begin{equation}\label{eq:read_off}
\dot q = t_\mathrm{C}\,, \qquad \dot\phi = a_{\mathrm{L}}\,, \qquad y = -\bpm{t_{{\rm S},a} \\ a_{{\rm S},t}}\,.
\end{equation}
Problem~\eqref{eq:dae_coordinate_free} imposes~$|\sV_t| + |\sV_a| + n_{\mathrm{D}} = n$ scalar conditions on the pair~$(t,a)$ which, by~\eqref{eq:dimension_count}, ranges over a space of dimension~$n$. An explicit state-space system is obtained precisely when~\eqref{eq:dae_coordinate_free} has a unique solution for every~$(e,u)$, since~\eqref{eq:read_off} then expresses~$\dot x$ and~$y$ as functions of~$(x,u)$.

To obtain explicit state-space (ODE) models from hypergraph representations, two configurations must be excluded: loops of elements whose across variables are known, and cut-sets of elements whose through variables are known. We make this precise with the following terminology. A set~$S \subseteq \sV$ {\em contains a loop} if there exists a nonzero~$t \in \mathcal{T}$ with~$t_{\sV \setminus S} = 0$, and {\em contains a cut-set} if there exists a nonzero~$a \in \mathcal{A}$ with~$a_{\sV\setminus S} = 0$. These agree with the usual graph-theoretic notions, by part~(iii) of the next lemma, which also characterises both properties in terms of the ranks of row submatrices of~$M$ and~$C$.

\begin{lemma}\label{lem:loops_cutsets}
Let~$S \subseteq \sV$.
\begin{enumerate}[label = {\rm (\roman*)}]
    \item $S$ contains no loop if, and only if, $\rank M_S = |S|$ or, equivalently, the restriction map~$\mathcal{A} \to \mR^{|S|}$, $a \mapsto a_S$, is surjective.
    \item $S$ contains no cut-set if, and only if, $\rank C_S = |S|$ or, equivalently, the restriction map~$\mathcal{T} \to \mR^{|S|}$, $t \mapsto t_S$, is surjective.
    \item If~$\sH$ satisfies~\ref{A:connected}--\ref{A:hypergraph_regular}, then, under the identification of Proposition~\ref{prop:duality}, $S$ contains a loop (respectively, cut-set) if, and only if, the corresponding set of edges of the elements=edges graph~$\sG$ contains a cycle (respectively, a cut-set) of~$\sG$.
\end{enumerate}
\end{lemma}

\begin{proof}
(i) A vector~$t$ with~$t_{\sV\setminus S} = 0$ lies in~$\mathcal{T}$ if, and only if, $M_S^\top t_S = 0$, which has a nonzero solution if, and only if, the rows of~$M_S$ are linearly dependent. For the second claim, since~$\mathcal{A} = \image M$, we have~$\{a_S : a \in \mathcal{A}\} = \image M_S$, which equals~$\mR^{|S|}$ if, and only if, $\rank M_S = |S|$.

(ii) is identical, with the roles of~$(M, \mathcal{T})$ and~$(C, \mathcal{A})$ interchanged. 

(iii) By Proposition~\ref{prop:duality}\ref{ls:dual_through_across}, $\mathcal{T}$ and~$\mathcal{A}$ are the cycle space and the cut space of~$\sG$ over~$\mR$. The support of a nonzero vector in the cycle space contains a cycle, and the support of a nonzero vector in the cut space contains a cut-set (see, for example,~\cite[Chapter~II]{MR1633290}). The converses hold because the signed indicator vector of a cycle (respectively, cut-set) lies in the cycle (respectively, cut) space.
\end{proof}

We shall require the following two structural conditions:
\begin{enumerate}[label = (B\arabic*)]
    \item \label{B:no_CE_loop} $\sV_a = \sV_{\mathrm{C}} \sqcup \sV_{{\rm S},a}$ contains no loop, that is, $\rank M_{\sV_a} = n_{\mathrm{C}} + n_{{\rm S},a}$;
    \item \label{B:no_LJ_cutset} $\sV_t = \sV_{\mathrm{L}} \sqcup \sV_{{\rm S},t}$ contains no cut-set, that is, $\rank C_{\sV_t} = n_{\mathrm{L}} + n_{{\rm S},t}$.
\end{enumerate}
In circuit language, \ref{B:no_CE_loop} states there is no loop consisting only of capacitors and voltage sources, and~\ref{B:no_LJ_cutset} states that there is no cut-set consisting only of inductors and current sources. The conditions are purely topological and depend only on element {\em types}, not on parameter values. By Lemma~\ref{lem:loops_cutsets}, both are rank tests on submatrices of~$M$ and~$C$.

For~$S = \emptyset$ we use the convention that~$M_S$ and~$C_S$ have no rows and rank zero, so that the empty set contains neither a loop nor a cut-set. In particular, \ref{B:no_CE_loop} (respectively, \ref{B:no_LJ_cutset}) holds trivially when~$\sV_a$ (respectively, $\sV_t$) is empty.

\subsection{A realisation theorem for linear dissipators}\label{sec:linear_dissipators}

Theorem~\ref{thm:linear_realisation} below is the main result of this section. In the linear case~$r(\xi) = R\xi$, problem~\eqref{eq:dae_coordinate_free} is governed by the linear map
\begin{equation}\label{eq:L_map}
L : \mathcal{T} \times \mathcal{A} \to \mR^{|\sV_t|} \times \mR^{|\sV_a|} \times \mR^{n_{\mathrm{D}}}\,, \qquad
L(t,a) := \big(t_{\sV_t},\, a_{\sV_a},\, a_{\mathrm{D}} - R\,t_{\mathrm{D}}\big)\,,
\end{equation}
since~\eqref{eq:dae_coordinate_free} reads~$L(t,a) = \big((e_{\mathrm{L}},u_t),\, (e_{\mathrm{C}},u_a),\, 0\big)$. In the following, the vector~$(e,u)$ is ordered as~$(e_{\mathrm{C}}, e_{\mathrm{L}}, u_a, u_t)$.

\begin{theorem}\label{thm:linear_realisation}
Let~$R \in \mR^{n_{\mathrm{D}} \times n_{\mathrm{D}}}$ satisfy~$\xi^\top R \xi > 0$ for all nonzero~$\xi \in \mR^{n_{\mathrm{D}}}$. The following statements hold.
\begin{enumerate}[label = {\rm (\roman*)}]
  \item \label{ls:L_invertible} The domain and codomain of~$L$ both have dimension~$n$, and~$L$ is invertible if, and only if, \ref{B:no_CE_loop} and~\ref{B:no_LJ_cutset} hold.
 \end{enumerate}
Assume now that~$L$ is invertible.
 \begin{enumerate}[resume*]
 \item \label{ls:explicit} There exist matrices~$\Theta \in \mR^{(n-n_{\mathrm{D}})\times(n-n_{\mathrm{D}})}$ and~$\Pi \in \mR^{n_{\mathrm{D}} \times (n-n_{\mathrm{D}})}$, depending only on~$M$, $C$, the element types, and~$R$, with the following property. For every state~$x$ and input~$u$, the conservation laws~\eqref{eq:circuit_conservation_laws} and the constitutive relations of Section~\ref{sec:element_classes} hold if, and only if,
  \begin{equation}\label{eq:explicit_linear}
  \bpm{\dot x \\ -y} = \Theta \bpm{\nabla H(x) \\ u}\,, \qquad t_{\mathrm{D}} = \Pi \bpm{\nabla H(x) \\ u}\,.
  \end{equation}
    In particular, partitioning the first~$n_x$ rows of~$\Theta$ conformally with~$(\nabla H(x), u)$ as~$\bpm{\Theta_{11} & \Theta_{12}}$, the state evolves according to the explicit ordinary differential equation
  \[
  \dot x = f(x,u) := \Theta_{11} \nabla H(x) + \Theta_{12}\, u\,,
  \]
  which is input-affine, and with~$\xi \mapsto \Theta_{11}\nabla H(\xi)$ locally Lipschitz.
  \item \label{ls:pH} If, in addition, $R = R^\top$, then
  \begin{equation}\label{eq:Theta_sym}
  \tfrac12\big(\Theta + \Theta^\top\big) = -\Pi^\top R\, \Pi \le 0\,.
  \end{equation}
  Consequently,~$\Theta = \Gamma - \Sigma$ with~$\Gamma := \tfrac12(\Theta - \Theta^\top)$ skew-symmetric and~$\Sigma := \Pi^\top R\, \Pi$ positive semi-definite of rank at most~$n_{\mathrm{D}}$. Partitioning conformally with~$(e,u)$ as
  \[
  \Gamma = \bpm{J & G \\ -G^\top & J_u}\,, \qquad \Sigma = \bpm{R_x & P \\ P^\top & S}\,,
  \]
  the system~\eqref{eq:explicit_linear} is the port-Hamiltonian system with feedthrough
  \begin{equation}\label{eq:pH_form}
  \dot x = (J - R_x)\nabla H(x) + (G - P)u\,, \qquad y = (G + P)^\top \nabla H(x) + (S - J_u) u\,,
  \end{equation}
 and along solutions
  \begin{equation}\label{eq:energy_balance_linear}
  \frac{\rd}{\rd t} H(x) = -t_{\mathrm{D}}^\top R\, t_{\mathrm{D}} + u^\top y \le u^\top y\,.
  \end{equation}
\end{enumerate}
\end{theorem}

Before giving the proof of Theorem~\ref{thm:linear_realisation}, we provide commentary in the form of a remark.

\begin{remark}\label{rem:linear_realisation}
\begin{enumerate}[label = (\alph*)]
    \item Only positive definiteness of the quadratic form of~$R$ is used in~\ref{ls:L_invertible}--\ref{ls:explicit}, and the necessity part of~\ref{ls:L_invertible} does not use~$R$ at all. Symmetry of~$R$ is used only in~\ref{ls:pH}.
    \item The Hamiltonians~$H_\mathrm{C}$ and~$H_\mathrm{L}$ may be nonlinear, because the state enters~\eqref{eq:dae_coordinate_free} only through the co-energy variables~$e = \nabla H(x)$. For quadratic Hamiltonians~$H(x) = \tfrac12 x^\top Q x$, \eqref{eq:explicit_linear} is the linear system~$\dot x = \Theta_{11} Q x + \Theta_{12} u$, $y = -\Theta_{21} Q x - \Theta_{22} u$, partitioned conformally.
    \item The feedthrough terms~$P$, $S$ and~$J_u$ are generically nonzero. For example, a resistor in a loop with a voltage source carries a current proportional to the source voltage. The upshot is that the general form~\eqref{eq:pH_form} is needed, not the more common form without feedthrough. For port-Hamiltonian systems with feedthrough, the reader is referred to~\cite{beattie2018linear} (see also~\cite{van2014port}).
    \item Assumptions~\ref{A:connected}--\ref{A:hypergraph_regular} are not used in Theorem~\ref{thm:linear_realisation}. The proof uses only that~$\mathcal{T}$ and~$\mathcal{A}$ are orthogonal complements, through Tellegen's theorem and the dimension count~\eqref{eq:dimension_count}. The upshot is that Theorem~\ref{thm:linear_realisation} applies verbatim to any pair of subspaces~$\mathcal{T}, \mathcal{A} \subseteq \mR^n$ with~$\mathcal{A} = \mathcal{T}^\perp$, which is relevant to the treatment of transducers in Section~\ref{sec:transducers}.
    \item {\em Differential-algebraic equations.} When~\ref{B:no_CE_loop} or~\ref{B:no_LJ_cutset} fails, then $L$ is singular, and the conservation laws and constitutive relations no longer determine~$\dot x$ as a function of~$(x,u)$. They still form a differential-algebraic equation (DAE), or descriptor system, in which some energy variables are algebraically constrained. Two cases should be distinguished. If the offending loop or cut-set consists of storage elements only, such as two capacitors in parallel, then the constraint couples energy variables, for instance~$\nabla H_{\mathrm{C},1}(q_1) = \nabla H_{\mathrm{C},2}(q_2)$, and~$n_x$ exceeds the order of complexity. Eliminating the redundant energy variables then recovers an explicit system in fewer states, and the DAE has index one in suitable variables, as in modified nodal analysis. If the loop or cut-set also contains a source, then the constraint involves the input, as for the current source in Example~\ref{ex:RLC_realisation}(b), where~$\nabla H_\mathrm{L}(\phi) = u_t$. Initial states must then be consistent with the input, $\dot x$ generically depends on~$\dot u$, and the DAE has index two~\cite{estevez2000structural,riaza2008differential}. For quadratic Hamiltonians the resulting DAE is linear, and it has recently been shown that such a DAE can be written as a standard input/state/output system, once it has been identified which of its variables are states, inputs and outputs~\cite{opmeer2026writing}. From this viewpoint, failure of~\ref{B:no_CE_loop} or~\ref{B:no_LJ_cutset} indicates that the full vector~$x$ of energy variables is not a suitable choice of state. Port-Hamiltonian descriptor formulations covering both cases are given in~\cite{beattie2018linear,gernandt2021port}.
\end{enumerate}
\end{remark}

\begin{proof}[Proof of Theorem~\ref{thm:linear_realisation}]
\ref{ls:L_invertible} Assume first that~\ref{B:no_CE_loop} and~\ref{B:no_LJ_cutset} hold.  By~\eqref{eq:dimension_count}, $\dim(\mathcal{T} \times \mathcal{A}) = n$. Since~$\sV = \sV_t \sqcup \sV_a \sqcup \sV_{\mathrm{D}}$, the codomain also has dimension~$n$, and so it suffices to show that~$L$ is injective. Suppose that~$L(t,a) = 0$, so that~$t_{\sV_t} = 0$, $a_{\sV_a} = 0$ and~$a_{\mathrm{D}} = R\,t_{\mathrm{D}}$. Tellegen's theorem gives
\[
0 = a^\top t = a_{\mathrm{D}}^\top t_{\mathrm{D}} = t_{\mathrm{D}}^\top R^\top t_{\mathrm{D}} = t_{\mathrm{D}}^\top R\, t_{\mathrm{D}}\,,
\]
so that~$t_{\mathrm{D}} = 0$, and hence~$a_{\mathrm{D}} = 0$. Now~$t \in \mathcal{T}$ vanishes outside~$\sV_a$, so~$t = 0$ by~\ref{B:no_CE_loop}, and~$a \in \mathcal{A}$ vanishes outside~$\sV_t$, so~$a = 0$ by~\ref{B:no_LJ_cutset}. Conversely, if~\ref{B:no_CE_loop} fails, then a nonzero~$t \in \mathcal{T}$ supported in~$\sV_a$ satisfies~$L(t,0) = 0$, and if~\ref{B:no_LJ_cutset} fails, then a nonzero~$a \in \mathcal{A}$ supported in~$\sV_t$ satisfies~$L(0,a) = 0$.

\ref{ls:explicit} By construction, the conservation laws and constitutive relations at a given instant are equivalent to~\eqref{eq:dae_coordinate_free} together with~\eqref{eq:read_off}, that is, to
\[
(t,a) = L^{-1}\big((e_{\mathrm{L}},u_t),\, (e_{\mathrm{C}},u_a),\, 0\big)
\]
together with~\eqref{eq:read_off}. The right-hand side depends linearly on~$(e,u)$, and~\eqref{eq:read_off} expresses~$\dot x$, $-y$ and~$t_{\mathrm{D}}$ linearly in terms of~$(t,a)$. This defines~$\Theta$ and~$\Pi$. The right-hand side~$\Theta(\nabla H(x),u)$ is locally Lipschitz in~$x$ because~$\nabla H$ is.

\ref{ls:pH} Let~$(t,a)$ be as in~\ref{ls:explicit}. Tellegen's theorem gives
\[
0 = a^\top t = e_{\mathrm{C}}^\top \dot q + \dot \phi^\top e_{\mathrm{L}} + u_a^\top t_{{\rm S},a} + a_{{\rm S},t}^\top u_t + t_{\mathrm{D}}^\top R\, t_{\mathrm{D}}
= e^\top \dot x - u^\top y + t_{\mathrm{D}}^\top R\, t_{\mathrm{D}}\,.
\]
By~\eqref{eq:explicit_linear}, $e^\top \dot x - u^\top y = (e,u)^\top \Theta\, (e,u)$ and~$t_{\mathrm{D}} = \Pi(e,u)$, so
\[
(e,u)^\top \Theta\, (e,u) = -(e,u)^\top \Pi^\top R\, \Pi\, (e,u) \quad \text{for all } (e,u)\,.
\]
Two real matrices define the same quadratic form if, and only if, their symmetric parts agree, which gives~\eqref{eq:Theta_sym}. The block form~\eqref{eq:pH_form} follows by writing out~$(\dot x, -y) = (\Gamma - \Sigma)(e,u)$. Finally, \eqref{eq:energy_balance_linear} is the identity above evaluated along a solution, using~$\frac{\rd}{\rd t}H(x) = e^\top \dot x$.
\end{proof}

\subsection{Computation and relation to classical methods}\label{sec:coordinates}

Theorem~\ref{thm:linear_realisation} involves no choice of coordinates. To compute~$\Theta$ and~$\Pi$, one represents~$L$ as an~$n \times n$ matrix by choosing coordinates for~$\mathcal{T}$ and~$\mathcal{A}$, and then solves a single square linear system. The two choices below both use {\em grounding}: under~\ref{A:connected} and~\ref{A:hypergraph_regular}, fix~$j_0 \in \sE$ and let~$M_0 \in \mR^{n \times (m-1)}$ denote~$M$ with column~$j_0$ deleted. Since~$M\mathbf{1} = 0$ by Lemma~\ref{lem:kernel_dimension_one}, the deleted column is minus the sum of the others, so that~$\image M_0 = \image M$ and~$\ker M_0^\top = \ker M^\top$. Moreover, $M_0$ has full column rank~$m-1$, because a vector in~$\ker M$ with a zero entry vanishes, by Lemma~\ref{lem:kernel_dimension_one}. For circuits, grounding is the choice of a reference node, and in Example~\ref{ex:msd} the natural choice is the wall.

There are then two natural coordinate representations of~$L$. 

(I) {\em Kernel representation.} \; Collect the unknowns of~\eqref{eq:dae_coordinate_free}, one for each element, in
\[
z := \bpm{\dot q \\ \dot \phi \\ t_{{\rm S},a} \\ a_{{\rm S},t} \\ t_{\mathrm{D}}} \in \mR^{n}\,,
\]
so that, by~\eqref{eq:read_off}, $z$ comprises~$t_{\sV_a}$, $a_{\sV_t}$ and~$t_{\mathrm{D}}$. Imposing~$t \in \mathcal{T}$ as~$M_0^\top t = 0$ and~$a \in \mathcal{A}$ as~$C^\top a = 0$, and writing~$M_{0,X}$ for the rows of~$M_0$ indexed by~$X \subseteq \sV$, problem~\eqref{eq:dae_coordinate_free} becomes
\begin{equation}\label{eq:K_R}
K_R\, z = \Lambda \bpm{e \\ u}\,, \qquad
K_R := \bpm{M_{0,\mathrm{C}}^\top & 0 & M_{0,{\rm S}a}^\top & 0 & M_{0,\mathrm{D}}^\top \\ 0 & C_{\mathrm{L}}^\top & 0 & C_{{\rm S}t}^\top & C_{\mathrm{D}}^\top R} \in \mR^{n \times n},
\end{equation}
with
\[
\Lambda := -\bpm{0 & M_{0,\mathrm{L}}^\top & 0 & M_{0,{\rm S}t}^\top \\ C_{\mathrm{C}}^\top & 0 & C_{{\rm S}a}^\top & 0} \in \mR^{n \times (n - n_{\mathrm{D}})}\,.
\]
Here~$M_{0,{\rm S}a} := M_{0,\sV_{{\rm S},a}}$, $C_{{\rm S}t} := C_{\sV_{{\rm S},t}}$, and so on. The matrix~$K_R$ is invertible if, and only if, $L$ is, and then~$\Theta = \bpm{I_{n - n_{\mathrm{D}}} & 0} K_R^{-1}\Lambda$ and~$\Pi = \bpm{0 & I_{n_{\mathrm{D}}}} K_R^{-1}\Lambda$.

(II) {\em Image representation.} \; Since~$\mathcal{T} = \image C$ and~$\mathcal{A} = \image M_0$, with~$C$ and~$M_0$ of full column rank, every pair~$(t,a) \in \mathcal{T} \times \mathcal{A}$ is uniquely of the form~$(C\lambda, M_0 v)$ with~$\lambda \in \mR^{n-m+1}$ (loop variables) and~$v \in \mR^{m-1}$ (hyperedge potentials, the grounded one set to zero). In these coordinates~$L$ is represented by the~$n \times n$ matrix
\[
\bpm{C_{\sV_t} & 0 \\ 0 & M_{0,\sV_a} \\ -R\, C_{\mathrm{D}} & M_{0,\mathrm{D}}}\,,
\]
which is the classical mixed loop-node, or hybrid, analysis of circuit theory.

%
%
\begin{example}\label{ex:RLC_realisation}
Consider again the RLC circuit from Example~\ref{ex:RLC}, depicted in Figure~\ref{fig:circuit}. We take~$(v_1,v_2,v_3,v_4)$ equal to the source, $L$, $C$ and~$R$, respectively. The incidence matrix~$M$ and vertex cycle matrix $C$ are as in~\eqref{eq:M_RLC} and~\eqref{eq:C_RLC}, respectively. Moreover, we take~$H_\mathrm{C}(q) = q^2/(2\gamma_{\mathrm{C}})$, $H_\mathrm{L}(\phi) = \phi^2/(2\gamma_{\mathrm{L}})$ and~$r(\xi) = \varrho\, \xi$ with~$\gamma_{\mathrm{C}}, \gamma_{\mathrm{L}}, \varrho > 0$.

{\em (a) Voltage source.} As drawn, $v_1$ is a voltage source~$u_a = E$, so that~$\sV_a = \{v_1, v_3\}$ and~$\sV_t = \{v_2\}$. Then~\ref{B:no_CE_loop}--\ref{B:no_LJ_cutset} hold: $\rank M_{\{v_1,v_3\}} = 2$, and the row of~$C$ indexed by~$v_2$ is nonzero. To compute, we choose to ground~$e_3$ and use the kernel representation (I), with~$z = (\dot q, \dot\phi, t_{{\rm S},a}, t_{\mathrm{D}})$:
\[
K_R = \bpm{0 & 0 & 1 & 0 \\ -1 & 0 & 0 & -1 \\ 0 & 1 & 0 & 0 \\ 0 & 0 & 0 & \varrho}\,, \qquad
\Lambda \bpm{e \\ u} = \bpm{e_{\mathrm{L}} \\ -e_{\mathrm{L}} \\ -e_{\mathrm{C}} - E \\ e_{\mathrm{C}}}\,,
\]
with~$\det K_R = \varrho \neq 0$. Solving gives~$t_{\mathrm{D}} = e_{\mathrm{C}}/\varrho$, $\dot q = -e_{\mathrm{C}}/\varrho + e_{\mathrm{L}}$, $\dot\phi = -e_{\mathrm{C}} - E$ and~$y = -t_{{\rm S},a} = -e_{\mathrm{L}}$. Hence,
\[
\Theta = \bpm{-1/\varrho & 1 & 0 \\ -1 & 0 & -1 \\ 0 & 1 & 0}\,, \quad
\Pi = \bpm{1/\varrho & 0 & 0}\,, \quad
\Sigma = \Pi^\top \varrho\, \Pi = \bpm{1/\varrho & 0 & 0 \\ 0 & 0 & 0 \\ 0 & 0 & 0}\,,
\]
in agreement with~\eqref{eq:Theta_sym}. The realisation~\eqref{eq:pH_form} has~$J = \spm{0 & 1 \\ -1 & 0}$, $R_x = \spm{1/\varrho & 0\\ 0 & 0}$, $G = \spm{0 \\ -1}$ and~$P = 0$, $S = 0$, $J_u = 0$:
\[
\dot x = \left(\bpm{0 & 1 \\ -1 & 0} - \bpm{1/\varrho & 0 \\ 0 & 0}\right)\bpm{q/\gamma_{\mathrm{C}} \\ \phi/\gamma_{\mathrm{L}}} + \bpm{0 \\ -1} E\,, \qquad y = -\frac{\phi}{\gamma_{\mathrm{L}}}\,.
\]

{\em (b) Current source.} Replace the voltage source of Figure~\ref{fig:circuit} by a current source~$u_t$, so that~$v_1$ is a through source and~$\sV_t = \{v_1, v_2\}$. The vector~$a = (1,-1,0,0)^\top$ satisfies~$C^\top a = 0$ and vanishes outside~$\sV_t$, so~\ref{B:no_LJ_cutset} fails, and~$L$ is not invertible by Theorem~\ref{thm:linear_realisation}. Physically, the inductor is in series with the current source, and~$\{v_1, L\}$ is a cut-set. Indeed, Kirchhoff's current law at hyperedge~$e_1$ reads~$t_\mathrm{L} = u_t$, that is, $\nabla H_\mathrm{L}(\phi) = u_t$. This is an algebraic constraint on the state, so the flux~$\phi$ is not an independent state, and no explicit realisation in~$x = (q,\phi)$ exists. Instead, the conservation laws and constitutive relations form a differential-algebraic equation of index two, in which~$\dot\phi$ depends on~$\dot u_t$; see Remark~\ref{rem:linear_realisation}(e). \hfill $\square$
\end{example}

%
%
\begin{example}\label{ex:msd_realisation}
Consider again the mass--spring--damper of Example~\ref{ex:msd}, with vertices~$(v_{\mathrm{s}}, v_{\mathrm{m}}, v_{\mathrm{k}}, v_{\mathrm{c}})$ and~$M$, $C$ as in~\eqref{eq:M_C_msd}. In the notation of Section~\ref{sec:element_classes}, the force source~$v_{\mathrm{s}}$ is a through source with~$u_t = \mathrm{F}$; the mass~$v_{\mathrm{m}}$ is an across-accumulator with energy state the momentum~$p$ and~$H_\mathrm{C}(p) = p^2/(2\mathrm{m})$; the spring~$v_{\mathrm{k}}$ is a through-accumulator with energy state the extension~$x$ and~$H_\mathrm{L}(x) = \mathrm{k}x^2/2$; and the damper~$v_{\mathrm{c}}$ is a dissipator with~$R = 1/\mathrm{c}$. Thus~$\sV_a = \{v_{\mathrm{m}}\}$, $\sV_t = \{v_{\mathrm{s}}, v_{\mathrm{k}}\}$ and~$\sV_{\mathrm{D}} = \{v_{\mathrm{c}}\}$. Conditions~\ref{B:no_CE_loop}--\ref{B:no_LJ_cutset} hold, since~$\rank M_{\sV_a} = 1$ and~$\rank C_{\sV_t} = 2$, so Theorem~\ref{thm:linear_realisation} applies.
 
To compute, ground the wall~$e_0$, so that~$M_0 = (1, -1, -1, -1)^\top$, and use the kernel representation~(I) with~$z = (\dot p, \dot x, a_{{\rm S},t}, t_{\mathrm{D}})$. The first row of~\eqref{eq:K_R} is the force balance at the junction~$e_1$, and the remaining three rows, one for each column of~$C$, state that the four elements share one velocity:
\[
K_R = \bpm{-1 & 0 & 0 & -1 \\ 0 & 0 & 1 & 0 \\ 0 & 1 & 1 & 0 \\ 0 & 0 & 1 & 1/\mathrm{c}}\,, \qquad
\Lambda \bpm{e \\ u} = \bpm{e_{\mathrm{L}} - \mathrm{F} \\ -e_{\mathrm{C}} \\ 0 \\ 0}\,,
\]
with~$\det K_R = 1/\mathrm{c} \neq 0$. Solving gives~$a_{{\rm S},t} = -e_{\mathrm{C}}$, $\dot x = e_{\mathrm{C}}$, $t_{\mathrm{D}} = \mathrm{c}\, e_{\mathrm{C}}$ and~$\dot p = \mathrm{F} - \mathrm{c}\, e_{\mathrm{C}} - e_{\mathrm{L}}$, so that~$y = -a_{{\rm S},t} = e_{\mathrm{C}}$. With~$(e,u)$ ordered as~$(e_{\mathrm{C}}, e_{\mathrm{L}}, \mathrm{F})$,
\[
\Theta = \bpm{-\mathrm{c} & -1 & 1 \\ 1 & 0 & 0 \\ -1 & 0 & 0}\,, \quad
\Pi = \bpm{\mathrm{c} & 0 & 0}\,, \quad
\tfrac12\big(\Theta + \Theta^\top\big) = \bpm{-\mathrm{c} & 0 & 0 \\ 0 & 0 & 0 \\ 0 & 0 & 0} = -\Pi^\top \frac{1}{\mathrm{c}}\, \Pi\,,
\]
in agreement with~\eqref{eq:Theta_sym}. The realisation~\eqref{eq:pH_form} has
\[
J = \bpm{0 & -1 \\ 1 & 0}, \quad R_x = \bpm{\mathrm{c} & 0 \\ 0 & 0}, \quad G = \bpm{1 \\ 0}, \quad \text{and}\quad P = 0, \; S = 0, \; J_u = 0\,,
\]
so that
\[
\bpm{\dot p \\ \dot x} = \left(\bpm{0 & -1 \\ 1 & 0} - \bpm{\mathrm{c} & 0 \\ 0 & 0}\right)\bpm{p/\mathrm{m} \\ \mathrm{k}x} + \bpm{1 \\ 0} \mathrm{F}\,, \qquad y = \frac{p}{\mathrm{m}}\,.
\]
That is, $\dot p = \mathrm{F} - \mathrm{k}x - (\mathrm{c}/\mathrm{m})\,p$ and~$\dot x = p/\mathrm{m}$, which is~$\mathrm{m}\ddot x + \mathrm{c}\dot x + \mathrm{k}x = \mathrm{F}$. The output~$y = p/\mathrm{m} =: v$ is the velocity of the mass, so that~$u^\top y = \mathrm{F} v$ is the power delivered by the force, and the energy balance~\eqref{eq:energy_balance_linear} reads
\[
\frac{\rd}{\rd t}\Big(\frac{p^2}{2\mathrm{m}} + \frac{\mathrm{k}x^2}{2}\Big) = -\mathrm{c}\, v^2 + \mathrm{F} v\,.
\]
\hfill $\square$
\end{example}
%
%
We conclude the section by relating Theorem~\ref{thm:linear_realisation} to existing approaches in the literature for extracting state-space equations. A generalisation of Theorem~\ref{thm:linear_realisation} to accommodate nonlinear dissipators is discussed briefly in Section~\ref{sec:nonlinear_outlook}.

%
%
\begin{remark}\label{rem:classical}
\begin{enumerate}[label = (\alph*)]
    \item {\em Relation to normal trees.} By Lemma~\ref{lem:loops_cutsets}(iii) and a standard matroid argument, \ref{B:no_CE_loop}--\ref{B:no_LJ_cutset} hold if, and only if, $\sG$ has a spanning tree containing every across-accumulator and across source and no through-accumulator or through source. This is exactly the condition under which the classical normal-tree procedure~\cite{rowell1997system,desilva2022modeling} selects {\em all} capacitor charges and inductor fluxes as states. To see this, view elements as edges of~$\sG$. Then~$\sV_a$ contains no cycle, and~$\sE_{\sG}\setminus\sV_t$ is connected and spanning because~$\sV_t$ contains no cut-set. A maximal forest of~$\sE_{\sG}\setminus\sV_t$ containing~$\sV_a$ is then a spanning tree of the required form, and the converse is immediate. As such, the contribution of the present formulation is not that it avoids trees as a matter of principle. Rather, the existence of a suitable tree is replaced by a statement about the subspaces~$\mathcal{T}$ and~$\mathcal{A}$, checkable by two rank tests, and the state equations then follow by solving a single square linear system.
    \item {\em Relation to modified nodal analysis (MNA).} \ref{B:no_CE_loop}--\ref{B:no_LJ_cutset} are stronger than the topological conditions under which MNA yields a differential-algebraic system of index at most one~\cite{estevez2000structural}, see also~\cite{riaza2008differential}. MNA tolerates loops consisting of capacitors only, and cut-sets consisting of inductors only, because it does not use every capacitor charge and inductor flux as a state. In the present formulation such configurations make~$L$ singular, because the corresponding energy states are algebraically constrained. Removing the redundant states is a natural next step.
    \item {\em Relation to implicit linear algebra.} With the state and input frozen, problem~\eqref{eq:dae_coordinate_free} is a static linear network in the sense of~\cite{narayanan2020implicit}, in which storage elements act as sources. Its unique solvability is characterised there by the condition that the solution space of the homogeneous problem is trivial~\cite[Corollary~22]{narayanan2020implicit}, and, for multiports, through the notions of regularity and rigidity~\cite{narayanan2020implicit,narayanan2021implicit}. Theorem~\ref{thm:linear_realisation}\ref{ls:L_invertible} is a special case adapted to the element classes of system dynamics: injectivity of~$L$ is precisely this triviality condition, and positive definiteness of~$R$ reduces it to the two rank tests~\ref{B:no_CE_loop} and~\ref{B:no_LJ_cutset}, which depend only on the topology and the element types. What Theorem~\ref{thm:linear_realisation} adds is the explicit state-space system and its port-Hamiltonian structure, which implicit linear algebra deliberately avoids~\cite{narayanan2016implicit}.
\end{enumerate}
\end{remark}

%
%
\section{Transducers}\label{sec:transducers}

Transducers are two-port, energy-converting elements, such as electrical transformers, levers, gear trains and electric motors. They are classically called transformers when the same system analogy is used in both subsystems, and gyrators when the two subsystems use opposite system analogies. A transducer violates Assumption~\ref{A:one-port}, and a naive treatment also violates Assumption~\ref{A:hypergraph_regular}, since it has four terminals. The purpose of this section is to show that, nevertheless, transducers fit into the framework of Sections~\ref{sec:preliminaries}--\ref{sec:state_space} after a single change: the nonzero entries of the incidence matrix may take real values other than~$\pm 1$. A transformer then becomes a single vertex of an elements=vertices hypergraph (Section~\ref{sec:transformers'}), Theorem~\ref{thm:linear_realisation} applies without change (Section~\ref{sec:transformer_realisation'}), and a gyrator becomes a transformer after the through and across variables of one of the two subsystems are interchanged, by replacing its incidence matrix with a vertex cycle matrix (Section~\ref{sec:gyrators'}).

\subsection{Weighted hypergraphs}\label{sec:weighted'}

As in Section~\ref{sec:vertex_edge_duality}, we identify a directed hypergraph with its incidence matrix. A {\em weighted directed hypergraph} is a triple~$\sH = (\sV, \sE, M)$ where~$M \in \mR^{n \times m}$ is an arbitrary real matrix, called the {\em weighted incidence matrix}. Vertex~$i$ belongs to the tail (respectively, head) of hyperedge~$j$ if~$M_{ij} > 0$ (respectively, $M_{ij} < 0$), with weight~$|M_{ij}|$. The directed hypergraphs of Section~\ref{sec:preliminaries} are those with entries in~$\{0, \pm 1\}$ for which every column contains both signs. We do not insist on the latter in this section: a hyperedge with empty head or tail, or even a zero column, causes no difficulty below, since only the matrix~$M$ enters. Through and across vertex and edge functions, the cycle matrices~$C$ and~$B$, and~$\ell = \rank M$ are defined exactly as in Section~\ref{sec:preliminaries}.

Some, but not all, of the results so far carry over. Lemma~\ref{lem:fundamental_subspaces} holds verbatim, since its proof uses only the identity~$\image M = (\ker M^\top)^\perp$, which is valid for every real matrix. Consequently,~$\mathcal{A} = \mathcal{T}^\perp$ and the dimension count~\eqref{eq:dimension_count} hold, and Theorem~\ref{thm:linear_realisation} applies by Remark~\ref{rem:linear_realisation}(d). Likewise, statements~\ref{ls:lem_double_dual} and~\ref{ls:lem_through_across} of Lemma~\ref{lem:vertex_edge_duality} hold verbatim, now without any hypothesis on the degrees, where the vertex-edge dual~$\sH^\top := (\sE, \sV, M^\top)$ is again a weighted directed hypergraph. By contrast, Lemma~\ref{lem:kernel_dimension_one}, Lemma~\ref{lem:vertex_edge_duality}\ref{ls:lem_regular} and Assumption~\ref{A:hypergraph_regular} rely on the entries~$\pm 1$ and do not carry over: $\ker M$ may have dimension greater than one, and~$\sH^\top$ need not be a graph. The latter is the source of genuine hyperedges in the elements=edges picture because a row of~$M$ with more than two nonzero entries, such as that of a transformer, becomes a column of~$M^\top$ and hence a hyperedge of~$\sH^\top$.

In the language of implicit linear algebra~\cite{narayanan2020implicit}, a device whose across and through variables range over a subspace and its orthogonal complement, respectively, is called a {\em multiport ideal transformer}. By Lemma~\ref{lem:fundamental_subspaces}, the interconnection structure of every weighted hypergraph, namely the pair~$(\mathcal{T}, \mathcal{A})$ with~$\mathcal{A} = \mathcal{T}^\perp$, is of this kind, and conversely every such pair arises from a weighted hypergraph, by taking~$M$ to be any matrix with~$\image M = \mathcal{A}$. Consequently, weighted hypergraphs describe exactly the interconnection structures that may contain ideal transformers. The contribution of the remainder of this section is combinatorial: a two-port transformer is a single weighted row of~$M$, read from the system diagram, and the realisation theory of Section~\ref{sec:state_space} applies to it directly.

\subsection{Transformers}\label{sec:transformers'}

The ideal transformer equations are
\begin{subequations}\label{eq:transformer'}
\begin{align}
    t_2 &= \alpha\, t_1\,, \label{eq:transformer_through'}\\
    a_2 &= -\frac{1}{\alpha}\, a_1\,, \label{eq:transformer_across'}
\end{align}
\end{subequations}
where the nonzero scalar~$\alpha$ is the {\em transformer ratio}, and~$(a_1, t_1)$ and~$(a_2, t_2)$ are the across and through variables of the primary and secondary ports, with associated reference directions as in Remark~\ref{rem:sign_convention}. In particular, $a_1 t_1 + a_2 t_2 = 0$, so the transformer is lossless.

\begin{figure}[h!]
\centering
\tikzset{
  elt/.style  = {circle, fill = black, draw, inner sep = 1.5pt, minimum size = 1.5pt},
  bus/.style  = {thick},
  arr/.style  = {thick, -latex},
  wt/.style   = {font = \footnotesize, fill = white, inner sep = 1pt},
  hl/.style   = {font = \small}
}
\begin{subfigure}{0.48\textwidth}
\centering
\begin{tikzpicture}[scale = 0.9]
  \draw[bus] (0,1.3) -- (1.5,1.3) node[hl, above, pos = 0.5] {$j_1$};
  \draw[bus] (0,-1.3) -- (1.5,-1.3) node[hl, below, pos = 0.5] {$k_1$};
  \node[elt, label = left:{$\mathrm{u}_1$}] (u1) at (0,0) {};
  \node[elt, label = below right:{$\mathrm{p}_1$}] (p1) at (1.5,0) {};
  \draw[bus] (u1) -- (0,1.3);    \draw[arr] (0,-1.3) -- (u1);
  \draw[arr] (1.5,1.3) -- (p1);  \draw[bus] (p1) -- (1.5,-1.3);
  \draw[bus] (3.7,1.3) -- (5.2,1.3) node[hl, above, pos = 0.5] {$j_2$};
  \draw[bus] (3.7,-1.3) -- (5.2,-1.3) node[hl, below, pos = 0.5] {$k_2$};
  \node[elt, label = below left:{$\mathrm{p}_2$}] (p2) at (3.7,0) {};
  \node[elt, label = right:{$\mathrm{u}_2$}] (u2) at (5.2,0) {};
  \draw[arr] (3.7,1.3) -- (p2);  \draw[bus] (p2) -- (3.7,-1.3);
  \draw[bus] (u2) -- (5.2,1.3);  \draw[arr] (5.2,-1.3) -- (u2);
  \draw[thick, dotted] (p1) -- node[above, font = \footnotesize] {\eqref{eq:transformer'}} (p2);
\end{tikzpicture}
\caption{$\sH^\circ$: two port vertices and~\eqref{eq:transformer'}}
\label{fig:tf_construction_a'}
\end{subfigure}\hfill
\begin{subfigure}{0.48\textwidth}
\centering
\begin{tikzpicture}[scale = 0.9]
  \draw[bus] (0,1.3) -- (1.6,1.3) node[hl, above, pos = 0.4] {$j_1$};
  \draw[bus] (0,-1.3) -- (1.6,-1.3) node[hl, below, pos = 0.4] {$k_1$};
  \draw[bus] (2.8,1.3) -- (4.4,1.3) node[hl, above, pos = 0.6] {$j_2$};
  \draw[bus] (2.8,-1.3) -- (4.4,-1.3) node[hl, below, pos = 0.6] {$k_2$};
  \node[elt, label = left:{$\mathrm{u}_1$}]  (u1) at (0,0) {};
  \node[elt, label = right:{$\mathrm{u}_2$}] (u2) at (4.4,0) {};
  \node[elt, label = {[hl]right:{$\,\mathrm{TF}$}}] (TF) at (2.2,0) {};
  \draw[bus] (u1) -- (0,1.3);   \draw[arr] (0,-1.3) -- (u1);
  \draw[bus] (u2) -- (4.4,1.3); \draw[arr] (4.4,-1.3) -- (u2);
  \draw[arr] (1.6,1.3) -- (TF);
  \draw[bus] (TF) -- (1.6,-1.3);
  \draw[arr] (2.8,1.3) -- node[wt, pos = 0.45] {$\alpha$} (TF);
  \draw[bus] (TF) -- node[wt, pos = 0.55] {$\alpha$} (2.8,-1.3);
\end{tikzpicture}
\caption{$\sH$: one weighted vertex~$\mathrm{TF}$}
\label{fig:tf_construction_b'}
\end{subfigure}
\caption{The transformer-vertex construction~\eqref{eq:tf_row'}. Each hyperedge is drawn as a branching line through its incident vertices, with an arrowhead at each vertex in its head; unlabelled incidences have weight~$1$. The vertices~$\mathrm{u}_1$ and~$\mathrm{u}_2$ stand for the remaining elements of the primary and secondary sides.}
\label{fig:tf_construction'}
\end{figure}
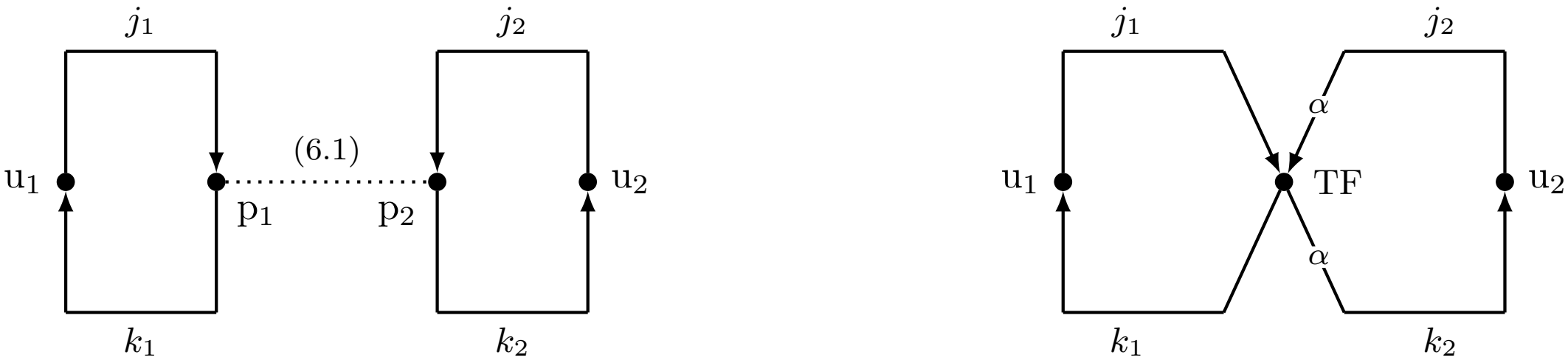

{\em Construction.} Consider a physical system containing a transformer, and model each of its two ports as if it were a one-port element, represented by vertices~$\mathrm{p}_1$ (primary) and~$\mathrm{p}_2$ (secondary). This yields an elements=vertices hypergraph~$\sH^\circ$ with vertex set~$\sV \sqcup \{\mathrm{p}_1, \mathrm{p}_2\}$, where~$|\sV| = n - 1$, and incidence matrix~$M^\circ \in \mR^{(n+1) \times m}$, in which~$m_{\mathrm{p}_1}, m_{\mathrm{p}_2} \in \mR^{1 \times m}$ denote the rows of the two ports and~$m_i$ the row of element~$i \in \sV$; see Figure~\ref{fig:tf_construction_a'}. The classical model of the system~\cite{rowell1997system} comprises the conservation laws on~$\sH^\circ$ together with~\eqref{eq:transformer'} imposed on the port variables. We instead replace the two port vertices by a single {\em transformer vertex}~$\mathrm{TF}$ with row
\begin{equation}\label{eq:tf_row'}
m_{\mathrm{TF}} := m_{\mathrm{p}_1} + \alpha\, m_{\mathrm{p}_2}\,,
\end{equation}
and constitutive relation
\begin{equation}\label{eq:tf_constitutive'}
a_{\mathrm{TF}} = 0\,, \qquad t_{\mathrm{TF}} \ \text{free.}
\end{equation}
We denote the resulting weighted hypergraph by~$\sH = (\sV \sqcup \{\mathrm{TF}\}, \sE, M)$, where~$M \in \mR^{n \times m}$ has rows~$m_i$, $i \in \sV$, and~$m_{\mathrm{TF}}$; see Figure~\ref{fig:tf_construction_b'}. Concretely, if the through variable of the primary port enters from junction~$j_1$ and leaves into junction~$k_1$, and similarly~$j_2$ and~$k_2$ for the secondary port, then the row of~$\mathrm{TF}$ has entries~$1$ at~$k_1$, $-1$ at~$j_1$, $\alpha$ at~$k_2$ and~$-\alpha$ at~$j_2$ (added together if some of these junctions coincide). No internal vertices or hyperedges are introduced, and~$\sH$ and~$\sH^\circ$ have the same hyperedges. In particular, $\mathrm{TF}$ carries a single pair~$(a_{\mathrm{TF}}, t_{\mathrm{TF}})$, like every other vertex. Unlike a one-port element, however, it is generally incident to four hyperedges, or fewer if some of~$j_1, k_1, j_2, k_2$ coincide, for example when the primary and secondary sides share a ground.

{\em Block structure.} The construction is most transparent in the common situation where the primary and secondary sides are connected only through the transformer, as in Figure~\ref{fig:tf_construction'}. Partition~$\sV = \sV_1 \sqcup \sV_2$ and~$\sE = \sE_1 \sqcup \sE_2$ into the elements and junctions of the two sides, and let
\[
M_1 = \bpm{M_{1,\sV_1} \\ m_{\mathrm{p}_1}} \quad \text{and} \quad M_2 = \bpm{m_{\mathrm{p}_2} \\ M_{2,\sV_2}}
\]
denote the incidence matrices of the two sides, each with its port regarded as a one-port element. Here, with slight abuse of notation, $m_{\mathrm{p}_k}$ also denotes the restriction of the port row to the columns~$\sE_k$, outside of which it vanishes. Ordering the rows as~$(\sV_1, \text{ports}, \sV_2)$ and the columns as~$(\sE_1, \sE_2)$, the construction~\eqref{eq:tf_row'} reads
\begin{equation}\label{eq:tf_block'}
M^\circ =
\left[\begin{array}{c|c}
 M_{1,\sV_1}      & 0 \\ \hline
 m_{\mathrm{p}_1} & 0 \\
 0                & m_{\mathrm{p}_2} \\ \hline
 0                & M_{2,\sV_2}
\end{array}\right]
\quad\longrightarrow\quad
M =
\left[\begin{array}{c|c}
 M_{1,\sV_1}      & 0 \\ \hline
 m_{\mathrm{p}_1} & \alpha\, m_{\mathrm{p}_2} \\ \hline
 0                & M_{2,\sV_2}
\end{array}\right]
\begin{array}{l}
 \}\ \sV_1 \\[2pt] \}\ \mathrm{TF} \\[2pt] \}\ \sV_2
\end{array}.
\end{equation}
The matrix~$M^\circ = \operatorname{diag}(M_1, M_2)$ is block diagonal: as hypergraphs, the two sides are disconnected, and in the classical model they are coupled only by the additional equations~\eqref{eq:transformer'}. In~$M$, the two port rows are instead added, after scaling the secondary one by~$\alpha$, so that the single row of~$\mathrm{TF}$ is the only coupling between the two sides, and~$M$ has one row fewer than~$M^\circ$ and the same columns. Writing~$t = (t_1, t_{\mathrm{TF}}, t_2)$ and~$v = (v_1, v_2)$ conformally, the conservation laws on~$\sH$ read
\[
M^\top t = 0 \iff
\begin{cases}
 M_{1,\sV_1}^\top t_1 + m_{\mathrm{p}_1}^\top\, t_{\mathrm{TF}} = 0\,, \\[2pt]
 M_{2,\sV_2}^\top t_2 + m_{\mathrm{p}_2}^\top\, \alpha\, t_{\mathrm{TF}} = 0\,,
\end{cases}
\qquad
a = Mv \iff
\begin{cases}
 a_{\sV_1} = M_{1,\sV_1} v_1\,, \\[2pt]
 a_{\mathrm{TF}} = m_{\mathrm{p}_1} v_1 + \alpha\, m_{\mathrm{p}_2} v_2\,, \\[2pt]
 a_{\sV_2} = M_{2,\sV_2} v_2\,.
\end{cases}
\]
The through law states that the primary side sees the port through variable~$t_{\mathrm{TF}}$ and the secondary side sees~$\alpha\, t_{\mathrm{TF}}$, which is~\eqref{eq:transformer_through'}. In the across law, $m_{\mathrm{p}_1} v_1$ and~$m_{\mathrm{p}_2} v_2$ are the port across variables~$a_1$ and~$a_2$, expressed through the junction potentials, so that~$a_{\mathrm{TF}} = a_1 + \alpha\, a_2$, and~\eqref{eq:tf_constitutive'} is~\eqref{eq:transformer_across'}. The individual port across variables are thus not entries of~$a$, but are recovered from the potentials. The block form~\eqref{eq:tf_block'} also shows that, if each side together with its port satisfies~\ref{A:hypergraph_regular}, then~$\ker M$ contains the constant vectors on~$\sE_1$ and on~$\sE_2$ separately, which is why one hyperedge must be grounded on each side (Remark~\ref{rem:transformer_vertex'}(c)). The following lemma shows that the construction is exact in general, without assuming the block structure.
\begin{lemma}\label{lem:transformer_vertex'}
Let~$\sH^\circ$ be a weighted directed hypergraph with two distinguished vertices~$\mathrm{p}_1, \mathrm{p}_2$, and let~$\sH$ be obtained by merging them into the vertex~$\mathrm{TF}$ with row~\eqref{eq:tf_row'}. Denote by~$\mathcal{T}^\circ, \mathcal{A}^\circ$ and~$\mathcal{T}, \mathcal{A}$ the through and across spaces of~$\sH^\circ$ and~$\sH$, respectively. The following statements hold.
\begin{enumerate}[label = {\rm (\roman*)}]
    \item \label{ls:tf_through'} The map~$t^\circ \mapsto t$, where~$t_i = t^\circ_i$ for~$i \in \sV$ and~$t_{\mathrm{TF}} = t^\circ_{\mathrm{p}_1}$, is a bijection from~$\{t^\circ \in \mathcal{T}^\circ : t^\circ_{\mathrm{p}_2} = \alpha\, t^\circ_{\mathrm{p}_1}\}$ onto~$\mathcal{T}$.
    \item \label{ls:tf_across'} For every~$v \in \mR^m$, the vectors~$a^\circ := M^\circ v$ and~$a := M v$ satisfy~$a_i = a^\circ_i$ for~$i \in \sV$ and~$a_{\mathrm{TF}} = a^\circ_{\mathrm{p}_1} + \alpha\, a^\circ_{\mathrm{p}_2}$. Consequently, a vector~$a \in \mR^n$ with~$a_{\mathrm{TF}} = 0$ belongs to~$\mathcal{A}$ if, and only if, there exists~$a^\circ \in \mathcal{A}^\circ$ satisfying~\eqref{eq:transformer_across'} at the ports and~$a^\circ_i = a_i$ for all~$i \in \sV$.
    \item \label{ls:tf_power'} For~$t$, $t^\circ$ as in~\ref{ls:tf_through'} and~$a$, $a^\circ$ as in~\ref{ls:tf_across'}, $a_{\mathrm{TF}}\, t_{\mathrm{TF}} = a^\circ_{\mathrm{p}_1} t^\circ_{\mathrm{p}_1} + a^\circ_{\mathrm{p}_2} t^\circ_{\mathrm{p}_2}$.
\end{enumerate}
In particular, the conservation laws on~$\sH$ together with~\eqref{eq:tf_constitutive'} are equivalent to the conservation laws on~$\sH^\circ$ together with the transformer equations~\eqref{eq:transformer'}, as far as the variables of the elements in~$\sV$ are concerned.
\end{lemma}

\begin{proof}
\ref{ls:tf_through'} If~$t^\circ_{\mathrm{p}_2} = \alpha\, t^\circ_{\mathrm{p}_1}$, then, by~\eqref{eq:tf_row'},
\[
(M^\circ)^\top t^\circ = \sum_{i \in \sV} m_i^\top t^\circ_i + \big(m_{\mathrm{p}_1} + \alpha\, m_{\mathrm{p}_2}\big)^\top t^\circ_{\mathrm{p}_1} = M^\top t\,,
\]
so that~$t^\circ \in \mathcal{T}^\circ$ if, and only if, $t \in \mathcal{T}$. The inverse map is given by~$t^\circ_{\mathrm{p}_1} = t_{\mathrm{TF}}$ and~$t^\circ_{\mathrm{p}_2} = \alpha\, t_{\mathrm{TF}}$.

\ref{ls:tf_across'} The first claim is immediate from~\eqref{eq:tf_row'}. If~$a = Mv \in \mathcal{A}$ with~$a_{\mathrm{TF}} = 0$, then~$a^\circ := M^\circ v \in \mathcal{A}^\circ$ agrees with~$a$ on~$\sV$, and~$a^\circ_{\mathrm{p}_1} + \alpha\, a^\circ_{\mathrm{p}_2} = a_{\mathrm{TF}} = 0$, which is~\eqref{eq:transformer_across'}. Conversely, if~$a^\circ = M^\circ v \in \mathcal{A}^\circ$ satisfies~\eqref{eq:transformer_across'} and agrees with~$a$ on~$\sV$, then~$Mv$ agrees with~$a$ on~$\sV$ and has~$\mathrm{TF}$-entry~$a^\circ_{\mathrm{p}_1} + \alpha\, a^\circ_{\mathrm{p}_2} = 0 = a_{\mathrm{TF}}$, so that~$a = Mv \in \mathcal{A}$.

\ref{ls:tf_power'} Using~$t^\circ_{\mathrm{p}_2} = \alpha\, t^\circ_{\mathrm{p}_1} = \alpha\, t_{\mathrm{TF}}$ and~\ref{ls:tf_across'},
\[
a_{\mathrm{TF}}\, t_{\mathrm{TF}} = \big(a^\circ_{\mathrm{p}_1} + \alpha\, a^\circ_{\mathrm{p}_2}\big) t^\circ_{\mathrm{p}_1} = a^\circ_{\mathrm{p}_1} t^\circ_{\mathrm{p}_1} + a^\circ_{\mathrm{p}_2} t^\circ_{\mathrm{p}_2}\,. \qedhere
\]
\end{proof}

\begin{remark}\label{rem:transformer_vertex'}
\begin{enumerate}[label = (\alph*)]
    \item {\em Interpretation.} The transformer vertex is a lossless element, by Lemma~\ref{lem:transformer_vertex'}\ref{ls:tf_power'} and~\eqref{eq:tf_constitutive'}. Its through variable~$t_{\mathrm{TF}}$ is the through variable of the primary port, and~$\alpha\, t_{\mathrm{TF}}$ is injected at the secondary port. Its across variable~$a_{\mathrm{TF}} = a_1 + \alpha\, a_2$ is a weighted sum of the two port across variables, and the relation~$a_{\mathrm{TF}} = 0$ is~\eqref{eq:transformer_across'}. Replacing~$\alpha$ by~$-\alpha$ amounts to interchanging~$j_2$ and~$k_2$, that is, to reversing the secondary port, and so we may assume that~$\alpha > 0$.
    \item {\em Locality.} The construction changes only the two port rows of~$M^\circ$. It introduces no auxiliary vertices or hyperedges, and no constraints beyond the incidence structure and~\eqref{eq:tf_constitutive'}. In particular, the across space of~$\sH$ is equal to~$\image M$, as for any hypergraph, and~\eqref{eq:transformer'} follows from the definitions of Section~\ref{sec:preliminaries} together with~\eqref{eq:tf_constitutive'}. Several transformers are handled by applying~\eqref{eq:tf_row'} once for each, and the same row describes a lever, a gear pair or a rack and pinion, with~$\alpha$ the corresponding lever, gear or radius ratio.
    \item {\em Grounding.} Since~$\mathrm{TF}$ is incident to four junctions, $\sH$ violates Assumption~\ref{A:hypergraph_regular}, and Lemma~\ref{lem:kernel_dimension_one} does not apply. Typically, $\ker M$ contains one constant vector for each part of the system that is connected only through transformers, for example the primary and secondary circuits of an isolating transformer, so that one hyperedge must be grounded in each part. More generally, the computations of Section~\ref{sec:coordinates} only require a matrix~$M_0$ whose columns form a basis of~$\image M$.
    \item {\em Duality.} By Lemma~\ref{lem:vertex_edge_duality}\ref{ls:lem_through_across}, which holds for weighted hypergraphs, the through and across vertex functions on~$\sH$ are the through and across edge functions on the vertex-edge dual~$\sH^\top$. In~$\sH^\top$ the transformer is a {\em single weighted hyperedge}, with tail~$\{k_1, k_2\}$ and head~$\{j_1, j_2\}$ and weights~$1$ and~$\alpha$. In the classical linear graph model, a transformer is represented by two edges, one for each port, together with~\eqref{eq:transformer'} as additional equations~\cite{rowell1997system}. By~\eqref{eq:tf_row'}, $\sH^\top$ merges these two edges into one hyperedge and absorbs~\eqref{eq:transformer'} into the incidence structure. Thus, a transformer is a weighted vertex in the elements=vertices picture and a weighted hyperedge in the elements=edges picture, and the two pictures remain vertex-edge duals of one another. This is the precise sense in which transducers force linear graphs to become hypergraphs.
    \item {\em Duality of the construction.} The construction~\eqref{eq:tf_row'} merges rows of the incidence matrix, so that~\eqref{eq:transformer_through'} is built into the through law, whereas~\eqref{eq:transformer_across'} is imposed by the constitutive relation~\eqref{eq:tf_constitutive'}. There is a dual construction, which merges rows of a vertex cycle matrix instead. Let~$C^\circ$ be a vertex cycle matrix of~$\sH^\circ$, with rows~$c_i$, $i \in \sV$, and~$c_{\mathrm{p}_1}, c_{\mathrm{p}_2}$ indexed by the ports, and let~$C$ have rows~$c_i$, $i \in \sV$, and
    \[
    c_{\mathrm{TF}} := c_{\mathrm{p}_1} - \frac{1}{\alpha}\, c_{\mathrm{p}_2}\,,
    \qquad\text{with constitutive relation} \qquad
    t_{\mathrm{TF}} = 0\,, \quad a_{\mathrm{TF}} \ \text{free.}
    \]
    Take~$\mathcal{T} := \image C$ and~$\mathcal{A} := \ker C^\top$ as the through and across spaces. The across law~$C^\top a = 0$ is then~$(C^\circ)^\top a^\circ = 0$ with~$a^\circ_{\mathrm{p}_1} = a_{\mathrm{TF}}$ and~$a^\circ_{\mathrm{p}_2} = -a_{\mathrm{TF}}/\alpha$, so that~\eqref{eq:transformer_across'} is built into the structure. For~$t = C\lambda$ and~$t^\circ = C^\circ \lambda$, on the other hand, $t_{\mathrm{TF}} = t^\circ_{\mathrm{p}_1} - t^\circ_{\mathrm{p}_2}/\alpha$, so that~$t_{\mathrm{TF}} = 0$ is~\eqref{eq:transformer_through'}. The proof of Lemma~\ref{lem:transformer_vertex'} carries over with the roles of~$M$ and~$C$, and of through and across variables, interchanged. In this version the transformer vertex behaves as a through source with input zero, and so enters condition~\ref{B:no_LJ_cutset} rather than~\ref{B:no_CE_loop} in Corollary~\ref{cor:transformer_realisation'}. The two constructions are related by Lemma~\ref{lem:swap'}: the dual construction on~$\sH^\circ$ is the construction~\eqref{eq:tf_row'}, with ratio~$-1/\alpha$, applied to the hypergraph with incidence matrix~$C^\circ$. The through--across symmetry of the framework is therefore preserved. We use~\eqref{eq:tf_row'} because its hyperedges are the junctions of the physical system, so that~$\sH$ is read directly from the system diagram.
\end{enumerate}
\end{remark}

\subsection{State-space realisations with transformers}\label{sec:transformer_realisation'}

Since the transformer vertex has a prescribed across variable and a free through variable, it behaves like an across source whose input is identically zero. The upshot is the following corollary.

\begin{corollary}\label{cor:transformer_realisation'}
Let~$\sH$ be a weighted directed hypergraph whose vertices are one-port elements, partitioned as in Section~\ref{sec:element_classes}, together with a set~$\sV_{\mathrm{TF}}$ of transformer vertices, each with constitutive relation~\eqref{eq:tf_constitutive'}. Regard each transformer vertex as an across source with input zero, so that~\ref{B:no_CE_loop} reads: $\sV_{\mathrm{C}} \sqcup \sV_{{\rm S},a} \sqcup \sV_{\mathrm{TF}}$ contains no loop. Then statements~\ref{ls:L_invertible}--\ref{ls:pH} of Theorem~\ref{thm:linear_realisation} hold. Moreover, deleting the rows and columns of~$\Theta$ and the columns of~$\Pi$ indexed by~$\sV_{\mathrm{TF}}$ yields matrices with the same properties, in which~$u$ and~$y$ comprise the inputs and outputs of the sources only, and the energy balance~\eqref{eq:energy_balance_linear} holds with these~$u$ and~$y$.
\end{corollary}

\begin{proof}
By Lemma~\ref{lem:fundamental_subspaces}, which holds for weighted hypergraphs, we have that $\mathcal{A} = \mathcal{T}^\perp$. By Remark~\ref{rem:linear_realisation}(d), this is all that the proof of Theorem~\ref{thm:linear_realisation} requires. The deleted columns of~$\Theta$ and~$\Pi$ multiply inputs that vanish identically, and the deleted rows of~$\Theta$ are the through variables~$t_{\mathrm{TF}}$, which are not outputs of interest. Deleting the same rows and columns from both sides of~\eqref{eq:Theta_sym} gives principal submatrices, so~\eqref{eq:Theta_sym} and the block structure~\eqref{eq:pH_form} persist. Finally, the transformer vertices contribute~$a_{\mathrm{TF}}^\top t_{\mathrm{TF}} = 0$ to Tellegen's theorem, which gives~\eqref{eq:energy_balance_linear}.
\end{proof}

Condition~\ref{B:no_CE_loop} now also excludes loops that pass through transformers, such as an ideal voltage source across the primary and a capacitor across the secondary. This is physically correct: the source then fixes the capacitor voltage, and the capacitor charge is not an independent state.

Well-posedness of static networks containing ideal transformers and gyrators is studied in~\cite{narayanan2021implicit}. There, transformer and gyrator constraints cannot be treated as algebraically independent of the topology, so that rigidity is tested by computation with a circuit simulator, and purely matroidal tests are left as an open problem. For the element classes of Section~\ref{sec:element_classes}, Corollary~\ref{cor:transformer_realisation'} instead gives rank tests on the weighted matrices~$M$ and~$C$, which moreover cover energy-storing elements. These tests are not purely combinatorial: with transformers, the ranks in~\ref{B:no_CE_loop} and~\ref{B:no_LJ_cutset} may depend on the transformer ratios, for example when transformers form a loop and the product of their ratios takes a particular value. The following example illustrates Corollary~\ref{cor:transformer_realisation'} in two energy domains.

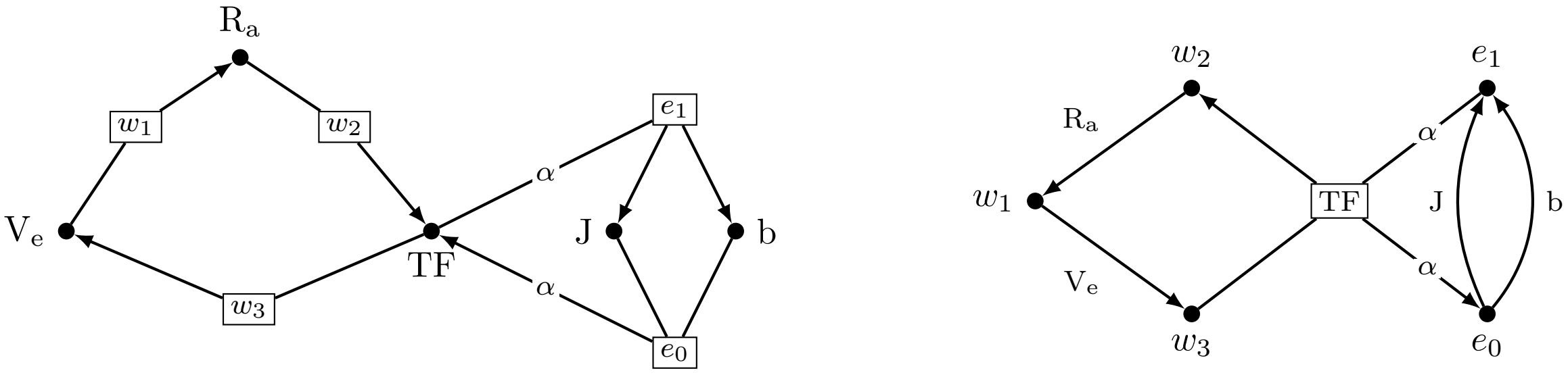
\begin{figure}[h!]
\centering
\tikzset{
  elt/.style = {circle, fill = black, draw, inner sep = 1.5pt, minimum size = 1.5pt},
  hyp/.style = {rectangle, draw, fill = white, inner sep = 2pt, font = \footnotesize},
  arr/.style = {thick, -latex},
  wt/.style  = {font = \footnotesize, fill = white, inner sep = 1pt}
}
\begin{subfigure}{0.48\textwidth}
\centering
\begin{tikzpicture}[scale = 0.85]
  \node[elt, label = left:{$\mathrm{V}_\mathrm{e}$}]  (Ve) at (0,0) {};
  \node[elt, label = above:{$\mathrm{R}_\mathrm{a}$}] (Ra) at (2,2) {};
  \node[elt, label = below:{$\mathrm{TF}$}]          (TF) at (4.2,0) {};
  \node[elt, label = left:{$\mathrm{J}$}]            (J)  at (6.3,0) {};
  \node[elt, label = right:{$\mathrm{b}$}]           (b)  at (7.7,0) {};
  \node[hyp] (w1) at (0.8,1.2) {$w_1$};
  \node[hyp] (w2) at (3.2,1.2) {$w_2$};
  \node[hyp] (w3) at (2.1,-0.9) {$w_3$};
  \node[hyp] (e1) at (7,1.4) {$e_1$};
  \node[hyp] (e0) at (7,-1.4) {$e_0$};
  \draw[thick] (Ve) -- (w1); \draw[arr] (w1) -- (Ra);
  \draw[thick] (Ra) -- (w2); \draw[arr] (w2) -- (TF);
  \draw[thick] (TF) -- (w3); \draw[arr] (w3) -- (Ve);
  \draw[thick] (TF) -- node[wt, pos = 0.5] {$\alpha$} (e1);
  \draw[arr] (e1) -- (J); \draw[arr] (e1) -- (b);
  \draw[thick] (J) -- (e0); \draw[thick] (b) -- (e0);
  \draw[arr] (e0) -- node[wt, pos = 0.5] {$\alpha$} (TF);
\end{tikzpicture}
\caption{Elements=vertices hypergraph~$\sH$}
\label{fig:dc_motor_H'}
\end{subfigure}\hfill
\begin{subfigure}{0.48\textwidth}
\centering
\begin{tikzpicture}[scale = 0.85]
  \node[elt, label = left:{$w_1$}]  (w1) at (0,0) {};
  \node[elt, label = above:{$w_2$}] (w2) at (1.8,1.3) {};
  \node[elt, label = below:{$w_3$}] (w3) at (1.8,-1.3) {};
  \node[elt, label = above:{$e_1$}] (e1) at (5.2,1.3) {};
  \node[elt, label = below:{$e_0$}] (e0) at (5.2,-1.3) {};
  \node[hyp] (TF) at (3.5,0) {$\mathrm{TF}$};
  \draw[arr] (w2) -- node[above left, font = \footnotesize] {$\mathrm{R}_\mathrm{a}$} (w1);
  \draw[arr] (w1) -- node[below left, font = \footnotesize] {$\mathrm{V}_\mathrm{e}$} (w3);
  \draw[arr, bend left = 25]  (e0) to node[left, font = \footnotesize] {$\mathrm{J}$} (e1);
  \draw[arr, bend right = 40] (e0) to node[right, font = \footnotesize] {$\mathrm{b}$} (e1);
  \draw[thick] (w3) -- (TF);
  \draw[thick] (e1) -- node[wt, pos = 0.45] {$\alpha$} (TF);
  \draw[arr] (TF) -- (w2);
  \draw[arr] (TF) -- node[wt, pos = 0.55] {$\alpha$} (e0);
\end{tikzpicture}
\caption{Vertex-edge dual~$\sH^\top$}
\label{fig:dc_motor_G'}
\end{subfigure}
\caption{DC motor of Example~\ref{ex:dc_motor'}. (a) Elements are vertices and junctions are hyperedges, drawn as boxes with arrows from tail to head; the motor is the single vertex~$\mathrm{TF}$. (b) Junctions are vertices and elements are edges; the motor is the single weighted hyperedge~$\mathrm{TF}$ with tail~$\{w_3, e_1\}$ and head~$\{w_2, e_0\}$. Unlabelled incidences have weight~$1$.}
\label{fig:dc_motor'}
\end{figure}

\begin{example}\label{ex:dc_motor'}
Consider a permanent-magnet DC motor with armature resistance~$\mathrm{R}_\mathrm{a}$, driven by a voltage source~$\mathrm{V}_\mathrm{e}$ and driving a rotor with moment of inertia~$\mathrm{J}$ and viscous friction coefficient~$\mathrm{b}$. Under the mobility analogy (angular velocity across, torque through), an ideal motor is a transformer~\cite{rowell1997system}: the torque is~$\alpha$ times the armature current, and the back-emf is~$\alpha$ times the angular velocity, where~$\alpha > 0$ is the motor constant. The electrical part has junctions~$w_1, w_2, w_3$, and, as in Example~\ref{ex:msd}, the mechanical part has the shaft~$e_1$ and the frame~$e_0$. Ordering the vertices as~$(\mathrm{V}_\mathrm{e}, \mathrm{R}_\mathrm{a}, \mathrm{TF}, \mathrm{J}, \mathrm{b})$ and the hyperedges as~$(w_1, w_2, w_3, e_1, e_0)$, and orienting the electrical elements consistently around the armature loop and the mechanical elements from the shaft to the frame, the weighted incidence matrix and a vertex cycle matrix are
\[
M = \bpm{1 & 0 & -1 & 0 & 0 \\ -1 & 1 & 0 & 0 & 0 \\ 0 & -1 & 1 & \alpha & -\alpha \\ 0 & 0 & 0 & -1 & 1 \\ 0 & 0 & 0 & -1 & 1}\,, \qquad
C = \bpm{1 & 0 \\ 1 & 0 \\ 1 & 0 \\ \alpha & 1 \\ 0 & -1}\,,
\]
see Figure~\ref{fig:dc_motor'}. The electrical and mechanical blocks of~$M$ are coupled only through the row of~$\mathrm{TF}$, which is~\eqref{eq:tf_row'}. Here~$\ell = 3$ and~$\dim \ker M = 2$, with one constant vector on the electrical and one on the mechanical junctions (Remark~\ref{rem:transformer_vertex'}(c)). The through law~$M^\top t = 0$ gives~$t_{\mathrm{V}_\mathrm{e}} = t_{\mathrm{R}_\mathrm{a}} = t_{\mathrm{TF}} =: i$, the armature current, and the torque balance~$\alpha\, i = t_\mathrm{J} + t_\mathrm{b}$ at the shaft. The across law~$C^\top a = 0$, together with~$a_{\mathrm{TF}} = 0$, gives~$a_\mathrm{J} = a_\mathrm{b} =: \omega$ and~$a_{\mathrm{V}_\mathrm{e}} + a_{\mathrm{R}_\mathrm{a}} + \alpha\, \omega = 0$, which is Kirchhoff's voltage law around the armature with the back-emf~$\alpha\, \omega$ supplied by the transformer vertex.

In the notation of Section~\ref{sec:element_classes}, $\mathrm{V}_\mathrm{e}$ is an across source with~$u_a = E$, the rotor~$\mathrm{J}$ is an across-accumulator with energy state the angular momentum~$p$ and~$H_\mathrm{C}(p) = p^2/(2\mathrm{J})$, so that~$e_{\mathrm{C}} = \omega$, and~$\mathrm{R}_\mathrm{a}$ and~$\mathrm{b}$ are dissipators with~$R = \operatorname{diag}(\mathrm{R}_\mathrm{a}, 1/\mathrm{b})$. Thus~$\sV_a = \{\mathrm{V}_\mathrm{e}, \mathrm{TF}, \mathrm{J}\}$, $\sV_t = \emptyset$ and~$\sV_{\mathrm{D}} = \{\mathrm{R}_\mathrm{a}, \mathrm{b}\}$. Condition~\ref{B:no_CE_loop} holds since the corresponding three rows of~$M$ are linearly independent, and~\ref{B:no_LJ_cutset} holds trivially. Solving the conservation laws gives
\[
y = -t_{\mathrm{V}_\mathrm{e}} = -i = \frac{E + \alpha\, \omega}{\mathrm{R}_\mathrm{a}}\,, \qquad t_\mathrm{b} = \mathrm{b}\, \omega\,, \qquad \dot p = t_\mathrm{J} = \alpha\, i - \mathrm{b}\, \omega = -\alpha\, y - \mathrm{b}\, \omega\,.
\]
After deleting the row and column of~$\mathrm{TF}$ as in Corollary~\ref{cor:transformer_realisation'}, and with~$(e,u)$ ordered as~$(\omega, E)$,
\[
\Theta = \bpm{-\mathrm{b} - \alpha^2/\mathrm{R}_\mathrm{a} & -\alpha/\mathrm{R}_\mathrm{a} \\ -\alpha/\mathrm{R}_\mathrm{a} & -1/\mathrm{R}_\mathrm{a}}\,, \qquad
\Pi = \bpm{-\alpha/\mathrm{R}_\mathrm{a} & -1/\mathrm{R}_\mathrm{a} \\ \mathrm{b} & 0}\,,
\]
and one checks that~$\Theta = -\Pi^\top R\, \Pi$, in agreement with~\eqref{eq:Theta_sym}. Since~$\Theta$ is symmetric, its skew-symmetric part vanishes, and~\eqref{eq:pH_form} has~$R_x = \mathrm{b} + \alpha^2/\mathrm{R}_\mathrm{a}$, $P = \alpha/\mathrm{R}_\mathrm{a}$ and~$S = 1/\mathrm{R}_\mathrm{a}$, with all other blocks zero:
\[
\dot p = -\Big(\mathrm{b} + \frac{\alpha^2}{\mathrm{R}_\mathrm{a}}\Big)\frac{p}{\mathrm{J}} - \frac{\alpha}{\mathrm{R}_\mathrm{a}}\, E\,, \qquad y = \frac{\alpha}{\mathrm{R}_\mathrm{a}}\, \frac{p}{\mathrm{J}} + \frac{1}{\mathrm{R}_\mathrm{a}}\, E\,.
\]
This is the standard first-order model~$\mathrm{J}\dot\omega + (\mathrm{b} + \alpha^2/\mathrm{R}_\mathrm{a})\,\omega = -(\alpha/\mathrm{R}_\mathrm{a})\,E$, where the sign of the right-hand side is fixed by the reference directions, as for the term~$-E$ in Example~\ref{ex:RLC_realisation}, and in which~$\alpha^2/\mathrm{R}_\mathrm{a}$ is the damping caused by the back-emf, that is, the armature resistance reflected through the transformer. The input enters only through the feedthrough term~$P$, as anticipated in Remark~\ref{rem:linear_realisation}(c), and the energy balance~\eqref{eq:energy_balance_linear} reads
\[
\frac{\rd}{\rd t}\Big(\frac{p^2}{2\mathrm{J}}\Big) = -\mathrm{R}_\mathrm{a}\, y^2 - \mathrm{b}\, \omega^2 + E\, y\,,
\]
where~$y$ is the current delivered by the source. If the armature resistance is removed, so that the source is connected directly to the motor, then the vector~$t$ with~$t_{\mathrm{V}_\mathrm{e}} = t_{\mathrm{TF}} = 1$, $t_\mathrm{J} = \alpha$ and~$t_\mathrm{b} = 0$ is a through vector supported in~$\sV_a$, so~\ref{B:no_CE_loop} fails. Physically, the source then fixes the angular velocity~$\omega = -E/\alpha$, and the angular momentum is not an independent state, as for the current source in Example~\ref{ex:RLC_realisation}(b). \hfill $\square$
\end{example}

\subsection{Gyrators}\label{sec:gyrators'}

An ideal gyrator is a two-port transducer governed by the equations
\begin{subequations}\label{eq:gyrator'}
\begin{align}
    t_2 &= \gamma\, a_1\,, \label{eq:gyrator_through'}\\
    a_2 &= -\frac{1}{\gamma}\, t_1\,, \label{eq:gyrator_across'}
\end{align}
\end{subequations}
where the nonzero scalar~$\gamma$ is the {\em gyration ratio}. Again~$a_1 t_1 + a_2 t_2 = 0$. Unlike a transformer, a gyrator relates the through variable at one port to the across variable at the other, so no single row of the form~\eqref{eq:tf_row'} can represent it. The following lemma provides the missing ingredient: interchanging through and across variables is itself realised by a weighted hypergraph.

\begin{lemma}\label{lem:swap'}
Let~$\sH = (\sV, \sE, M)$ be a weighted directed hypergraph with vertex cycle matrix~$C \in \mR^{n \times (n - \ell)}$, and let~$\sH^\sharp$ denote the weighted directed hypergraph with the same vertices and weighted incidence matrix~$C$. Then the through (respectively, across) vertex functions on~$\sH^\sharp$ are precisely the across (respectively, through) vertex functions on~$\sH$, that is,
\[
\mathcal{T}^\sharp = \mathcal{A} \quad \text{and} \quad \mathcal{A}^\sharp = \mathcal{T}\,.
\]
The hypergraph~$\sH^\sharp$ depends on the choice of~$C$, but its through and across spaces do not.
\end{lemma}

\begin{proof}
By definition and Lemma~\ref{lem:fundamental_subspaces}, $\mathcal{T}^\sharp = \ker C^\top = \image M = \mathcal{A}$ and~$\mathcal{A}^\sharp = \image C = \ker M^\top = \mathcal{T}$.
\end{proof}

If~$\sH$ satisfies~\ref{A:connected}--\ref{A:hypergraph_regular}, then~$C$ may be chosen with entries in~$\{0, \pm 1\}$, for instance from the fundamental cycles of the graph~$\sH^\top$ with respect to a spanning tree. If, moreover, $\sH^\top$ is a plane, bridgeless graph, then one may take~$C$ to be its face matrix (Lemma~\ref{lem:edge_face_swap}), and~$\sH^\sharp$ is the vertex-edge dual of the edge-face dual of~$\sH^\top$. Lemma~\ref{lem:swap'} shows that planarity is not needed for the interchange.

\begin{example}[Example~\ref{ex:msd}, continued]\label{ex:impedance'}
Under the {\em impedance analogy}, force is the across variable and velocity the through variable. The four elements of the mass--spring--damper then carry a common through variable, and so lie in a single loop. Orienting all four consistently around the loop, the elements=vertices hypergraph~$\sH_{\rm imp}$ is a $4$-cycle with hyperedges~$f_1, \ldots, f_4$ and incidence matrix
\[
M_{\rm imp} = \bpm{1 & 0 & 0 & -1 \\ -1 & 1 & 0 & 0 \\ 0 & -1 & 1 & 0 \\ 0 & 0 & -1 & 1}\,,
\]
with rows ordered as~$(v_{\mathrm{s}}, v_{\mathrm{m}}, v_{\mathrm{k}}, v_{\mathrm{c}})$. Its through and across spaces are
\[
\mathcal{T}_{\rm imp} = \operatorname{span}\{\mathbf{1}\} \qquad \text{and} \qquad \mathcal{A}_{\rm imp} = \{a \in \mR^4 : \mathbf{1}^\top a = 0\}\,.
\]
Let~$\mathcal{T}_{\rm mob}$ and~$\mathcal{A}_{\rm mob}$ denote the through and across spaces of the mobility-analogy hypergraph~$\sH$ of Example~\ref{ex:msd}, so that~$\mathcal{A}_{\rm mob} = \operatorname{span}\{(1,-1,-1,-1)^\top\}$ and~$\mathcal{T}_{\rm mob} = \{t \in \mR^4 : t_{\mathrm{s}} = t_{\mathrm{m}} + t_{\mathrm{k}} + t_{\mathrm{c}}\}$. Writing~$D := \operatorname{diag}(-1, 1, 1, 1)$ for the reversal of the reference direction of the source, we obtain
\[
\mathcal{T}_{\rm imp} = D\,\mathcal{A}_{\rm mob} \qquad \text{and} \qquad \mathcal{A}_{\rm imp} = D\,\mathcal{T}_{\rm mob}\,.
\]
(In general, reversing the reference directions of some elements replaces~$M$ by~$DM$ for a diagonal matrix~$D$ with entries~$\pm 1$, and so maps~$\mathcal{T}$ and~$\mathcal{A}$ to~$D\mathcal{T}$ and~$D\mathcal{A}$.) Thus changing the analogy interchanges the through and across spaces, up to a change of reference directions, which is what Lemma~\ref{lem:swap'} does. The two constructions need not produce the same hypergraph, however. The hypergraph~$\sH^\sharp$ of Lemma~\ref{lem:swap'}, with incidence matrix~$C$ from~\eqref{eq:M_C_msd}, has three hyperedges, whereas~$\sH_{\rm imp}$ has four. Their through and across spaces agree up to~$D$, which illustrates the final statement of Lemma~\ref{lem:swap'}. \hfill $\square$
\end{example}
%
%
The next result is the gyrator analogue of Lemma~\ref{lem:transformer_vertex'} --- it applies the interchange of Lemma~\ref{lem:swap'} to one subsystem, and then the transformer construction~\eqref{eq:tf_row'}.

\begin{proposition}\label{prop:gyrator'}
Let~$\sH_1 = (\sV_1 \sqcup \{\mathrm{p}_1\}, \sE_1, M_1)$ and~$\sH_2 = (\sV_2 \sqcup \{\mathrm{p}_2\}, \sE_2, M_2)$ be weighted directed hypergraphs with disjoint vertex and hyperedge sets, connected by a gyrator~\eqref{eq:gyrator'} with port~$1$ at~$\mathrm{p}_1$ and port~$2$ at~$\mathrm{p}_2$. Let~$C_1$ be a vertex cycle matrix of~$\sH_1$, with row~$c_{\mathrm{p}_1}$ indexed by~$\mathrm{p}_1$, and let~$\sH$ be the weighted directed hypergraph with vertices~$\sV_1 \sqcup \{\mathrm{GY}\} \sqcup \sV_2$ and weighted incidence matrix
\[
M = \bpm{C_{1,\sV_1} & 0 \\ c_{\mathrm{p}_1} & \gamma\, m_{\mathrm{p}_2} \\ 0 & M_{2,\sV_2}}\,,
\]
where~$m_{\mathrm{p}_2}$ is the row of~$M_2$ indexed by~$\mathrm{p}_2$, and~$C_{1,\sV_1}$ and~$M_{2,\sV_2}$ are the remaining rows. Then the conservation laws on~$\sH_1$ and~$\sH_2$ together with~\eqref{eq:gyrator'} are equivalent to the conservation laws on~$\sH$ together with~$a_{\mathrm{GY}} = 0$, under the identification
\[
t_i \leftrightarrow a_i\,, \quad a_i \leftrightarrow t_i \quad (i \in \sV_1)\,, \qquad t_i \leftrightarrow t_i\,, \quad a_i \leftrightarrow a_i \quad (i \in \sV_2)\,,
\]
of the variables of the elements other than the gyrator.
\end{proposition}

\begin{proof}
Let~$\sH_1^\sharp$ have weighted incidence matrix~$C_1$. By Lemma~\ref{lem:swap'}, the pair~$(\tilde t, \tilde a) := (a, t)$ of vertex functions on~$\sH_1$ is a through--across pair on~$\sH_1^\sharp$ if, and only if, $(t, a)$ is a through--across pair on~$\sH_1$. In these variables~\eqref{eq:gyrator'} reads~$t_2 = \gamma\, \tilde t_1$ and~$a_2 = -\tilde a_1/\gamma$, which is~\eqref{eq:transformer'} with~$\alpha = \gamma$, primary port~$\mathrm{p}_1$ in~$\sH_1^\sharp$ and secondary port~$\mathrm{p}_2$ in~$\sH_2$. The weighted hypergraph with block-diagonal incidence matrix~$\operatorname{diag}(C_1, M_2)$ has through and across spaces~$\mathcal{T}_1^\sharp \times \mathcal{T}_2$ and~$\mathcal{A}_1^\sharp \times \mathcal{A}_2$, and merging~$\mathrm{p}_1$ and~$\mathrm{p}_2$ as in~\eqref{eq:tf_row'} yields~$M$. The claim now follows from Lemma~\ref{lem:transformer_vertex'}.
\end{proof}

\begin{remark}\label{rem:gyrator'}
Corollary~\ref{cor:transformer_realisation'} applies to~$\sH$ in Proposition~\ref{prop:gyrator'}, with~$\mathrm{GY}$ in place of~$\mathrm{TF}$, once the element classes of~$\sV_1$ are relabelled according to the interchange~$(\tilde t, \tilde a) = (a, t)$. Across-accumulators become through-accumulators with the same energy state and Hamiltonian, and vice versa; across sources become through sources, and vice versa; and a dissipator~$a_{\mathrm{D}} = R\, t_{\mathrm{D}}$ becomes~$\tilde a_{\mathrm{D}} = R^{-1} \tilde t_{\mathrm{D}}$. Here~$R$ is invertible, and~$\xi^\top R^{-1} \xi = \eta^\top R\, \eta > 0$ for~$\xi = R\eta \neq 0$, so the hypothesis of Theorem~\ref{thm:linear_realisation} is preserved. Since~$\tilde a_i \tilde t_i = a_i t_i$, absorbed powers and the energy balance are unchanged. Consequently, Theorem~\ref{thm:linear_realisation} applies to systems in which each gyrator joins two subsystems that are otherwise disconnected, as in Proposition~\ref{prop:gyrator'}, subject to~\ref{B:no_CE_loop} and~\ref{B:no_LJ_cutset} for the resulting weighted hypergraph~$\sH$; these conditions are stated in terms of the relabelled element classes, so that loops of~$\sH_1$ enter as cut-sets of~$\sH_1^\sharp$, and conversely. The construction extends to several gyrators whenever the subsystems admit a consistent assignment of through--across interchanges, such that each gyrator joins a swapped and an unswapped subsystem. This holds, in particular, when the subsystems and gyrators form a tree, and more generally when their interconnection graph is bipartite. Extending Proposition~\ref{prop:gyrator'} to such networks, including those with multiple interconnection paths, and treating configurations that do not admit a consistent assignment of interchanges, are left for future work.
\end{remark}

\section{Summary and outlook}\label{sec:summary}
 
\subsection{Summary}\label{sec:summary_summary}

We have developed a directed hypergraph framework for the modelling of lumped-parameter physical systems, in which elements are represented as vertices and junctions as
hyperedges. The framework is applicable across energy domains and provides a unified description of conservation laws, state-space realisations and ideal transducers. The principal results are as follows.
\begin{enumerate}[label = (\roman*)]
\item
{\em Modelling and conservation laws.}
The elements=vertices hypergraph can be constructed
directly from a physical system diagram
(Section~\ref{sec:modelling_hypergraph}).
Through and across variables are functions on its
vertices, and their conservation laws are expressed
using the incidence matrix~$M$ and a vertex cycle
matrix~$C$.
The corresponding spaces are orthogonal complements,
providing a strengthened form of Tellegen's theorem
(Lemma~\ref{lem:fundamental_subspaces}).

\item
{\em Duality.}
For systems comprising one-port elements, the classical
elements=edges linear graph is precisely the vertex-edge
dual of the elements=vertices hypergraph
(Proposition~\ref{prop:duality}).
The two representations carry the same through and
across variables and conservation laws. This duality
is algebraic and does not require planarity.

\item
{\em State-space realisations.}
For linear dissipators and possibly nonlinear energy
storage, we have established necessary and sufficient
rank conditions for the conservation laws and
constitutive relations to determine an explicit
state-space system (Theorem~\ref{thm:linear_realisation}).
These conditions exclude loops of elements with
prescribed across variables and cut-sets of elements
with prescribed through variables.
When they hold, the resulting system admits a
port-Hamiltonian representation with feedthrough.
The construction depends only on the orthogonality
of the through and across spaces, rather than on a
particular choice of coordinates or graph representation.

\item
{\em Transducers.}
By allowing weighted incidence matrices, ideal
transformers can be incorporated directly into the
hypergraph as single vertices, with their defining
relations absorbed into the incidence structure and
a zero-across constitutive relation
(Section~\ref{sec:transformers'}).
The state-space realisation theorem then extends
to systems containing such transducers
(Corollary~\ref{cor:transformer_realisation'}).
Gyrators can also be accommodated by interchanging
the through and across variables of one subsystem
(Proposition~\ref{prop:gyrator'}).
In the vertex-edge dual, a transformer is represented
by a single weighted hyperedge, revealing how
transducers naturally extend classical linear graphs
to hypergraphs.
\end{enumerate}

The encoding of ideal transformers by weighted incidence rows is natural, and related constructions appear in classical network theory and in implicit linear algebra (Section~\ref{sec:intro}). The contribution here is to place it within the hypergraph and duality framework, where it yields the realisation result of Corollary~\ref{cor:transformer_realisation'} and the planarity-free treatment of gyrators.

More broadly, the dynamics of an interconnected physical system are determined by two ingredients: its interconnection structure, that is, how the elements are connected, including through transducers, and the constitutive relations of the elements themselves. The weighted elements=vertices hypergraph captures the first ingredient completely. It is read directly from the system diagram, and it determines the through and across spaces, and hence every conservation law. Theorem~\ref{thm:linear_realisation} and Corollary~\ref{cor:transformer_realisation'} make the division of labour between the two ingredients precise. Whether an explicit state-space model exists depends only on the hypergraph and the element types, through the rank conditions~\ref{B:no_CE_loop} and~\ref{B:no_LJ_cutset}, and for one-port elements only on the topology. The realisation itself, and hence the dynamics, combines the hypergraph with the parameters of the elements. Summarising, we contend that the hypergraph approach proposed provides a framework in which the influence of network structure on dynamics can be isolated, and studied with hypergraph-theoretic tools, in questions of analysis, decomposition and control. Sections~\ref{sec:summary_splitting}--\ref{sec:nonlinear_outlook} outline some of these questions.

\subsection{Interconnection, splitting and an energy-balance method}\label{sec:summary_splitting}

The energy-balance approach to optimal control of~\cite{guiver2024energy} rests on splitting a physical system into two subsystems: one containing the external source and all dissipators, and its complement, which contains the control source. On the linear graph, this splitting is a two-vertex separator. We comment briefly on its hypergraph counterpart, which we expect to be the starting point of a hypergraph energy-balance method.

{\em Interconnection.} Two subsystems, viewed as super-elements, are interconnected by two shared junctions~$e_a, e_b$. In the elements=vertices hypergraph these are two hyperedges joining the two super-elements, and in the elements=edges graph they are two vertices joining two super-edges. In both pictures the conservation laws yield the interconnection conditions
\begin{equation}\label{eq:interconnection}
t_1 = t_2 \qquad \text{and} \qquad a_1 + a_2 = 0\,,
\end{equation}
which form a power-conserving negative-feedback interconnection. More generally, connecting multiports across their ports is the matched composition of implicit linear algebra, and the implicit duality theorem shows that the orthogonality of through and across spaces is preserved under such connections~\cite{narayanan2016implicit,narayanan2020implicit}. This provides a natural algebraic setting for interconnecting and splitting hypergraph models.

{\em Splitting.} Conversely, partitioning the elements as~$\sV = S \sqcup S^{\rm c}$ defines a cut of~$\sH$, whose cut-set~$\partial S \subseteq \sE$ consists of the hyperedges meeting both~$S$ and~$S^{\rm c}$. A cut-set of size one cannot carry a two-terminal interconnection, since by the through law the net through variable entering the single cut hyperedge from~$S$ vanishes. The relevant splittings are therefore cuts with~$|\partial S| = 2$. In the terminology of~\cite{willems2010terminals}, the subsystem~$S$ is then a two-terminal circuit, and so a one-port, which is what makes the energy exchanged between~$S$ and~$S^{\rm c}$ well defined. For~$|\partial S| \geq 3$ the total power entering~$S$ is still well defined, since all of its terminals together form a port, but~$S$ is no longer a one-port. Replacing~$S$ by a single source element joined to the two cut hyperedges yields a valid elements=vertices hypergraph for~$S^{\rm c}$, with one of the conditions~\eqref{eq:interconnection} as its input and the other as its output. By Proposition~\ref{prop:duality}, two-hyperedge cuts of~$\sH$ correspond precisely to two-vertex separators of~$\sG$, recovering the splitting condition of~\cite{guiver2024energy}. Moreover, finding a smallest subsystem containing the external source and the dissipators is a minimum~$(s,t)$-cut problem on~$\sH$, to which standard hypergraph cut algorithms apply~\cite{veldt2022hypergraph}.

{\em Relation to hypergraph partitioning.} Hypergraph partitioning is a mature field, driven largely by VLSI design~\cite{schweikert1972proper,karypis1999multilevel,kucar2004hypergraph} and its applications such as logic emulation~\cite{li2022high}. Its standard objective, however, is to divide a hypergraph into a prescribed number of parts of balanced size while minimising the number, or total weight, of cut hyperedges, without regard to the physical roles of the vertices. The splitting required here is of a different kind: a minimum cut separating the control source from the external source and the dissipators, in which, moreover, a cut-set of exactly two hyperedges is required for a two-terminal interconnection. Such constrained cut problems on hypergraphs can be reduced to cut problems on graphs~\cite{veldt2022hypergraph}. Adapting partitioning algorithms to the constraints arising from the energy-balance method is a further question for future work.

{\em Towards a hypergraph energy-balance method.} The above suggests that the energy-balance method of~\cite{guiver2024energy} can be formulated directly on the elements=vertices hypergraph, combining the cut structure above with the state-space realisations of Section~\ref{sec:state_space} for the two subsystems. The transducer construction of Section~\ref{sec:transducers} suggests a further possibility: by the block structure~\eqref{eq:tf_block'}, a transformer vertex couples two subsystems through a single weighted row, and so is a natural place at which to split a multi-domain system. This is consistent with the observation of~\cite{willems2010terminals} that proper sub-ports of a connected circuit arise only through multiport elements such as transformers; compare Remark~\ref{rem:transformer_vertex'}(c). Developing this method, and establishing when the resulting control problems are well posed, is the subject of future work.
 
\subsection{Comparison with bond graphs}\label{sec:summary_bond}
 
Bond graphs~\cite{paynter1961analysis,borutzky2010bond} are a well-established alternative graphical methodology for multi-domain physical systems. Like linear graphs and the present hypergraphs, they describe the exchange of energy through pairs of power-conjugate variables, and they include transformers and gyrators. We record some initial points of comparison, leaving a detailed study to future work.
\begin{enumerate}[label = (\roman*)]
    \item {\em Representation.} Bond graphs introduce two types of junction, $0$-junctions (common effort) and $1$-junctions (common flow), connected by bonds to the elements. Therefore, constructing a bond graph requires decomposing a schematic into series and parallel connections. The elements=vertices hypergraph is read directly from the schematic, and needs no auxiliary junction nodes: elements are vertices and junctions are hyperedges.
    \item {\em Duality.} The elements=vertices hypergraph and the elements=edges linear graph are vertex-edge duals, with incidence matrices~$M$ and~$M^\top$ (Proposition~\ref{prop:duality}). We are not aware of an analogous duality relating bond graphs to either representation.
    \item {\em Transducers.} In bond graphs, transformers and gyrators are two-port nodes whose port relations are imposed in addition to the junction structure. Here, a transformer is absorbed into the incidence structure as a single weighted vertex (or, dually, a single weighted hyperedge), and a gyrator reduces to a transformer by a through--across interchange (Section~\ref{sec:transducers}).
    \item {\em Causality and realisations.} In bond graphs, the existence of an explicit state-space model is typically checked by causality assignment, and dependent storage elements appear as storage elements in derivative causality. Conditions~\ref{B:no_CE_loop} and~\ref{B:no_LJ_cutset} play the corresponding role here, as rank tests on~$M$ and~$C$. Making this correspondence precise is an interesting future question.
    \item {\em Interconnection versus energy transfer.} Willems~\cite{willems2010terminals} argues that interconnection is the sharing of variables at terminals, whereas energy transfer is defined only along ports, and on this basis criticises descriptions of interconnection in terms of power exchange, as in bond graphs. In the elements=vertices hypergraph the two roles are separated: hyperedges are interconnections, at which across and through variables are shared, while each vertex is a one-port, or a transformer vertex, and carries a power-conjugate pair (Assumption~\ref{A:hypergraph_regular} and Lemma~\ref{lem:transformer_vertex'}\ref{ls:tf_power'}).
\end{enumerate}
 
\subsection{Nonlinear dissipators and further directions}\label{sec:nonlinear_outlook}

Theorem~\ref{thm:linear_realisation} is established for linear dissipators, although nonlinear energy-storage relations are permitted. For a nonlinear dissipator characteristic~$r$, the instantaneous problem~\eqref{eq:dae_coordinate_free} becomes nonlinear. Conditions~\ref{B:no_CE_loop} and~\ref{B:no_LJ_cutset} remain necessary for it to have unique solutions, since otherwise a nonzero through vector supported in~$\sV_a$, or across vector supported in~$\sV_t$, can be added to any solution without changing the data. The resulting systems have a natural interpretation as Lur'e-type feedback interconnections (see, for example,~\cite{jayawardhana2011circle,MR4023134}) of a linear power-conserving structure~\cite{vanderschaft2013port} with the static nonlinearity~$r$, closed through the dissipator ports. Since such realisations generically have feedthrough (Remark~\ref{rem:linear_realisation}(c)), the instantaneous problem then contains an implicit algebraic equation, and its solvability is a well-posedness question for Lur'e systems with feedthrough. Such questions may be addressed using monotone-operator methods~\cite{deimling2010nonlinear}, or, without monotonicity or passivity assumptions, using global inversion theorems~\cite{guiver2026well}. Non-monotone characteristics, for example of tunnel diodes, can lead to non-uniqueness and impasse points~\cite{riaza2008differential}. A systematic treatment is also left for future work.
 
Finally, we close by highlighting that further future directions include: structural, for example matroidal, tests of well-posedness for networks with transducers, a question raised in~\cite{narayanan2021implicit}, for which the rank conditions of Corollary~\ref{cor:transformer_realisation'} are a starting point; removing redundant energy states when~\ref{B:no_CE_loop} or~\ref{B:no_LJ_cutset} fails, in the spirit of modified nodal analysis (Remark~\ref{rem:classical}(b)); gyrator networks to which Proposition~\ref{prop:gyrator'} does not apply, such as cycles containing an odd number of gyrators; and dynamic or modulated transducers, whose ratio depends on time or on the state.

\textbf{Declarations}

The author declares no competing interests. The remainder of this statement relates to the use of generative AI.
The core ideas underpinning this work, and its motivation, trace their roots back to the paper~\cite{guiver2024energy}. The research for that paper was performed, and subsequently written up, without generative AI. Since that work was completed, the capabilities of generative AI in theoretical and mathematical research have advanced substantially.
Writing in 2026, these developments are still relatively new to many researchers, including the author, and the author has been
experimenting with generative AI partly in an attempt to better understand its capabilities and limitations in the context of research.

Consequently, the generative AI tools Copilot, Gemini, Claude, and ChatGPT, have all been used at various points during the development and preparation of this manuscript. These tools assisted with exploring mathematical ideas, identifying relevant literature, discussing possible proof strategies, improving the exposition and presentation of results, and producing technical diagrams. All mathematical arguments have been critically assessed and verified by the author, who takes full responsibility for the content of the manuscript.

The author has sought to follow emerging principles and recommendations concerning the responsible use of AI in mathematical research, including those discussed in~\cite{liu2026notes,alper2026leiden}, and to be transparent about the use of these tools in the current work.

{\footnotesize %

\def\cprime{$'$}
}
\end{document}